\documentclass[twocolumn,tighten,amsmath]{aastex702}
\DeclareRobustCommand{\angstromunit}{\textnormal{\usefont{T1}{pnc}{m}{n}\symbol{197}}}
\providecommand{\apjl}{Astrophys. J. Lett.}
\providecommand{\apjs}{Astrophys. J. Suppl. Ser.}
\providecommand{\aap}{Astron. Astrophys.}

\providecommand{\lya}{Ly$\alpha$}

\providecommand{\cii}{C~{\sc ii}}
\providecommand{\mum}{\ifmmode{\rm \mu m}\else{$\mu$m}\fi}

\providecommand{\hi}{H~{\sc i}}

\providecommand{\kms}{km~s$^{-1}$}

\providecommand{\ci}{C~{\sc i}}
\providecommand{\civ}{C~{\sc iv}}
\providecommand{\oi}{O~{\sc i}}

\providecommand{\mgii}{Mg~{\sc ii}}
\providecommand{\sii}{Si~{\sc ii}}
\providecommand{\siii}{Si~{\sc iii}}
\providecommand{\siiv}{Si~{\sc iv}}
\providecommand{\feii}{Fe~{\sc ii}}
\providecommand{\alii}{Al~{\sc ii}}
\providecommand{\aliii}{Al~{\sc iii}}

\shorttitle{CI-LLS}
\shortauthors{Zou et al.}
\submitjournal{AAS}
\suppressAffiliations
\makeatletter
\g@addto@macro\frontmatter@above@affiliation@script{
  \ifsuppressAffiliations
    \par\smallskip
    {\centering\normalfont\small\itshape (The full author list and affiliations are provided at the end of the paper.)\par}
  \fi
}
\makeatother

\begin{document}

\title{\boldmath A cold gas pocket enriched by early massive stars in the outskirts of a massive halo}
\correspondingauthor{Siwei Zou}

\author[orcid=0000-0002-3983-6484]{Siwei Zou}
\affiliation{Chinese Academy of Sciences South America Center for Astronomy, National Astronomical Observatories, Chinese Academy of Sciences, Beijing, China.}
\affiliation{Departamento de Astronom\'ia, Universidad de Chile, Santiago, Chile.}
\email[show]{zousw@bao.ac.cn}

\author[orcid=0000-0003-3174-7054]{Louise Welsh}
\affiliation{Centre for Extragalactic Astronomy, Durham University, Durham, UK.}
\email{louise.a.welsh@durham.ac.uk}

\author[orcid=0000-0002-5777-1629]{Pasquier Noterdaeme}
\affiliation{Institut d'Astrophysique de Paris, CNRS-SU, UMR\,7095, Paris, France.}
\email{noterdaeme@iap.fr}

\author[orcid=0000-0001-8421-5890]{Dylan Nelson}
\affiliation{Zentrum f\"ur Astronomie, Institut f\"ur Theoretische Astrophysik, Universit\"at Heidelberg, Heidelberg, Germany.}
\email{dnelson@uni-heidelberg.de}

\author[orcid=0009-0006-4654-5868]{Patrick Petitjean}
\affiliation{Institut d'Astrophysique de Paris, CNRS-SU, UMR\,7095, Paris, France.}
\email{ppetitje@iap.fr}

\author[orcid=0000-0002-6290-3198]{Manuel Aravena}
\affiliation{Instituto de Estudios Astrof\'isicos, Facultad de Ingenier\'ia y Ciencias, Universidad Diego Portales, Santiago, Chile.}
\email{manuel.aravenaa@mail.udp.cl}

\author[orcid=0000-0002-7299-2876]{Zhi-Yu Zhang}
\affiliation{School of Astronomy and Space Science, Nanjing University, Nanjing, China.}
\affiliation{Key Laboratory of Modern Astronomy and Astrophysics (Nanjing University), Ministry of Education, Nanjing, China.}
\email{zzhang@nju.edu.cn}

\author[orcid=0000-0003-3693-3091]{Valentina D'Odorico}
\affiliation{INAF--Osservatorio Astronomico di Trieste, Trieste, Italy.}
\affiliation{IFPU--Institute for Fundamental Physics of the Universe, Trieste, Italy.}
\email{valentina.dodorico@inaf.it}

\author[orcid=0000-0001-7925-238X]{Naoki Yoshida}
\affiliation{Department of Physics, The University of Tokyo, Tokyo, Japan.}
\affiliation{Kavli Institute for the Physics and Mathematics of the Universe (WPI), The University of Tokyo Institutes for Advanced Study, The University of Tokyo, Kashiwa, Chiba, Japan.}
\affiliation{Research Center for the Early Universe, School of Science, The University of Tokyo, Tokyo, Japan.}
\email{naoki.yoshida@ipmu.jp}

\author[orcid=0000-0003-2658-7893]{Fran\c{c}oise Combes}
\affiliation{Observatoire de Paris, LUX, Coll\`ege de France, CNRS, PSL University, Sorbonne University, Paris, France.}
\email{francoise.combes@obspm.fr}

\author[orcid=0000-0003-3310-0131]{Xiaohui Fan}
\affiliation{Steward Observatory, University of Arizona, Tucson, AZ, USA.}
\email{xfan@arizona.edu}

\author[orcid=0000-0001-8467-6478]{Zheng Cai}
\affiliation{Department of Astronomy, Tsinghua University, Beijing, China.}
\email{zcai@tsinghua.edu.cn}

\author[orcid=0000-0002-9508-3667]{Roberto J. Assef}
\affiliation{Instituto de Estudios Astrof\'isicos, Facultad de Ingenier\'ia y Ciencias, Universidad Diego Portales, Santiago, Chile.}
\email{roberto.assef@mail.udp.cl}

\author[orcid=0000-0002-7864-3327]{C\'edric Ledoux}
\affiliation{European Southern Observatory, Santiago, Chile.}
\email{cledoux@eso.org}

\author[orcid=0000-0003-0389-0902]{Sebasti\'an L\'opez}
\affiliation{Departamento de Astronom\'ia, Universidad de Chile, Santiago, Chile.}
\email{slopez@das.uchile.cl}

\author[orcid=0000-0003-2027-8221]{Pierre Cox}
\affiliation{Institut d'Astrophysique de Paris, CNRS-SU, UMR\,7095, Paris, France.}
\email{pierre.cox@iap.fr}

\author[orcid=0000-0002-4900-6628]{Claude-Andr\'e Faucher-Gigu\`ere}
\affiliation{Department of Physics and Astronomy and CIERA, Northwestern University, Evanston, IL, USA.}
\email{cgiguere@northwestern.edu}

\author[orcid=0000-0002-2775-0595]{Rodrigo Herrera-Camus}
\affiliation{Departamento de Astronom\'ia, Universidad de Concepci\'on, Concepci\'on, Chile.}
\affiliation{Millennium Nucleus for Galaxies (MINGAL), Concepci\'on, Chile.}
\email{rhc@udec.cl}

\author[orcid=0000-0003-0111-8249]{Yunjing Wu}
\affiliation{Kavli Institute for the Physics and Mathematics of the Universe (WPI), The University of Tokyo Institutes for Advanced Study, The University of Tokyo, Kashiwa, Chiba, Japan.}
\email{yunjing.wu@ipmu.jp}

\author[orcid=0000-0003-4176-6486]{Linhua Jiang}
\affiliation{Department of Astronomy, School of Physics, Peking University, Beijing, China.}
\affiliation{Kavli Institute for Astronomy and Astrophysics, Peking University, Beijing, China.}
\email{jiangKIAA@pku.edu.cn}

\author[orcid=0000-0002-5464-9943]{Toru Misawa}
\affiliation{Center for General Education, Shinshu University, Matsumoto, Nagano, Japan.}
\email{misawatr@shinshu-u.ac.jp}

\author[orcid=0000-0002-7919-245X]{Kseniia Telikova}
\affiliation{Instituto de Astrof\'isica, Pontificia Universidad Cat\'olica de Chile, Santiago, Chile.}
\email{ks.telikova@mail.ru}


\begin{abstract}
Theory predicts that cold gas in galaxy outskirts can host metal-poor massive-star formation and preserve its chemical signatures, but direct observations remain scarce. We identify cold gas traced by neutral carbon at $z=1.5441$ toward quasar J1341+1852, when the Universe was about four billion years old. The absorber has $\log N_{\rm HI}=18.24\pm0.06$ and the lowest measured neutral-hydrogen and metal column densities in a sample of 66 neutral-carbon systems. The sample was selected from $41\,696$ SDSS quasar spectra. ALMA detects a gas-rich galaxy with a stellar mass of approximately $2\times10^{11}\,M_\odot$ at a projected separation of 156~kpc. Gas models favor dense gas below 100~K, predict molecular hydrogen, and require additional warmer ionized material to account for the higher ions. High-resolution Magellan/MIKE spectroscopy gives integrated silicon-to-oxygen and carbon-to-oxygen ratios approximately three and two times solar, respectively, at an oxygen abundance below one-quarter solar. The silicon enhancement persists in the central component and under the tested dust-depletion prescriptions. Solar relative abundances fail to reproduce the tested cold-phase silicon and aluminum diagnostics. Comparisons with stellar yields and stochastic enrichment models are consistent with enrichment by a few massive stars, potentially including core-collapse supernovae and hypernovae from metal-free progenitors. None of one million TNG50-1/SALSA mock sightlines reproduces the complete absorber. This system identifies very cold, potentially molecular halo gas as a candidate reservoir of massive-star enrichment signatures well after reionization and provides a benchmark for modelling small-scale circumgalactic structure.
\end{abstract}

\section{Introduction}
\label{sec:introduction}

The first stars began enriching the gas from which later generations of stars formed \citep{abel02,BrommLarson2004,klessen23}. Following star formation from nearly pristine gas across cosmic time is essential for tracing this early enrichment \citep{liu20}. JWST observations have revealed possible signatures of metal-free stars in an ionized gas clump a few physical kiloparsecs from GN-z11, a young galaxy in an overdensity at $z\simeq10.6$ \citep{maiolino24,scholtz24}. Near the end of reionization, JWST also mapped a metal-poor galaxy overdensity on comoving megaparsec scales near a quasar absorber with a possible first-star imprint at $z=5.945$ \citep{li26}. Quasar spectra reveal near-pristine gas and candidate signatures of early enrichment at high redshift \citep{Fumagalli2011,cooke11,welsh19,Saccardi2023,Sodini2024,bosman26}. Ancient metal-poor globular clusters preserve a complementary stellar record of early galaxy assembly \citep{vandenberg13}, while observations of young compact clusters during reionization offer a view of how such systems may have formed \citep{vanzella23}. A key question is how long the chemical signatures of early massive stars remain detectable in the cold gas that galaxies accrete and recycle.

Simulations suggest that metal-free stars can form in pockets of nearly pristine gas in the outskirts of massive halos, even after their central regions have been enriched \citep{tornatore07,liu20,venditti23}. For halos of Milky Way mass today, models estimate that clusters formed in cold streams in the main progenitor at $z\gtrsim6$ could account for about 30\% of the present-day mass in metal-poor globular clusters, with the remainder largely accreted through mergers \citep{mandelker18}. Measuring the physical conditions and chemistry of cold halo gas thus probes a reservoir that can preserve the products of early stars and may have supplied material for ancient metal-poor star clusters. Yet this gas is faint in emission, can have a low covering fraction, and contains a very cold phase that remains poorly resolved in current cosmological simulations \citep{farber22,farber23,mandelker20,mandelker21,schimek24}.

Here we report a cold gas pocket traced by neutral-carbon (\ci) absorption at $z=1.5441$ toward quasar J1341+1852 ($z_{\rm em}=2.00$). Identified in a search of $41\,696$ SDSS quasar spectra, the system has the lowest measured \hi~and metal column densities among the 66 selected \ci~absorbers \citep{ledoux15,zou18,zou20}. Follow-up observations were obtained with VLT/X-shooter \citep{zou20}. We combine new high-resolution ($R\sim40\,000$) Magellan/MIKE spectroscopy with observations from the Atacama Large Millimeter/submillimeter Array (ALMA) to examine its physical conditions, relative abundances and galaxy environment.

We present the observations and data reduction in Section~\ref{sec:data}. Section~\ref{sec:analysis} presents the absorption-line measurements, gas models and stellar-yield comparisons. We discuss the robustness of the abundance pattern, galaxy environment and implications for simulations in Section~\ref{sec:discussion}, and summarize our conclusions in Section~\ref{sec:conclusions}.

We adopt a flat $\Lambda$CDM cosmology with $H_0=70~{\rm km~s^{-1}~Mpc^{-1}}$, $\Omega_{\rm m}=0.3$, and $\Omega_{\Lambda}=0.7$ in this work.

\section{Observations and Data Reduction}
\label{sec:data}

\label{subsec:obs}

\subsection{Magellan/MIKE and VLT/X-shooter Spectroscopy}
\label{subsec:spectroscopy}

All quoted projected separations are physical distances. We observed J1341+1852 with the Magellan Inamori Kyocera Echelle (MIKE) spectrograph \citep{Bernstein2003} in 2023 April, using a $0.5^{\prime\prime}\times5.0^{\prime\prime}$ slit and $2\times2$ binning. Six exposures of 3600 s gave a total integration time of 6.0 h. The resolving power was $R\simeq40\,000$, corresponding to a velocity resolution of 7.5~\kms. The data were reduced with the Carnegie Python pipeline, CarPy, including bias subtraction, flat-fielding, order tracing, ThAr wavelength calibration, sky subtraction and optimal extraction \citep{Kelson2000,Kelson2003}. We also used the previously obtained VLT/X-shooter spectra for transitions outside the MIKE coverage \citep{zou20}.

\subsection{ALMA Observations and CO Emission-line Search}
\label{subsec:alma_obs}

ALMA Band 3 observations were obtained on 2026 January 31 under programme 2025.1.01346.S (PI: S. Zou), targeting CO(2--1) at $z_{\rm abs}=1.5441$. The compact 12-m array provided baselines of 15.0--499.8 m and 1996 s on source. Four spectral windows were centred at 90.604, 90.979, 101.021 and 102.979 GHz, each spanning 1.875 GHz with 240 channels. The channel spacing was 7.813 MHz, or 25.85~\kms~at the expected line frequency of 90.617 GHz. Calibration used CASA 6.6.6-17 and ALMA pipeline 2025.1.0.35 \citep{CASA2022}. The line cube was generated with \texttt{tclean}, Briggs weighting (robust 0.5), $0.3''$ pixels and no deconvolution (\texttt{niter=0}). The synthesized beam was $2.48''\times1.71''$ at a position angle of $-48.82^\circ$, and the primary-beam FWHM was $66.1''$. The rms was $0.39~\mathrm{mJy\,beam^{-1}}$ per native channel and $0.28~\mathrm{mJy\,beam^{-1}}$ after averaging to 51.7~\kms, increasing to $0.35~\mathrm{mJy\,beam^{-1}}$ near G1 after primary-beam correction. We inspected spectra rebinned to 50--80~\kms~and display three-channel boxcar-smoothed spectra. The continuum image had a bandwidth of 6.554 GHz, a $2.26''\times1.53''$ beam and an rms of $16~\mu\mathrm{Jy\,beam^{-1}}$.

\begin{figure*}
\centering
\includegraphics[height=0.45\textheight]{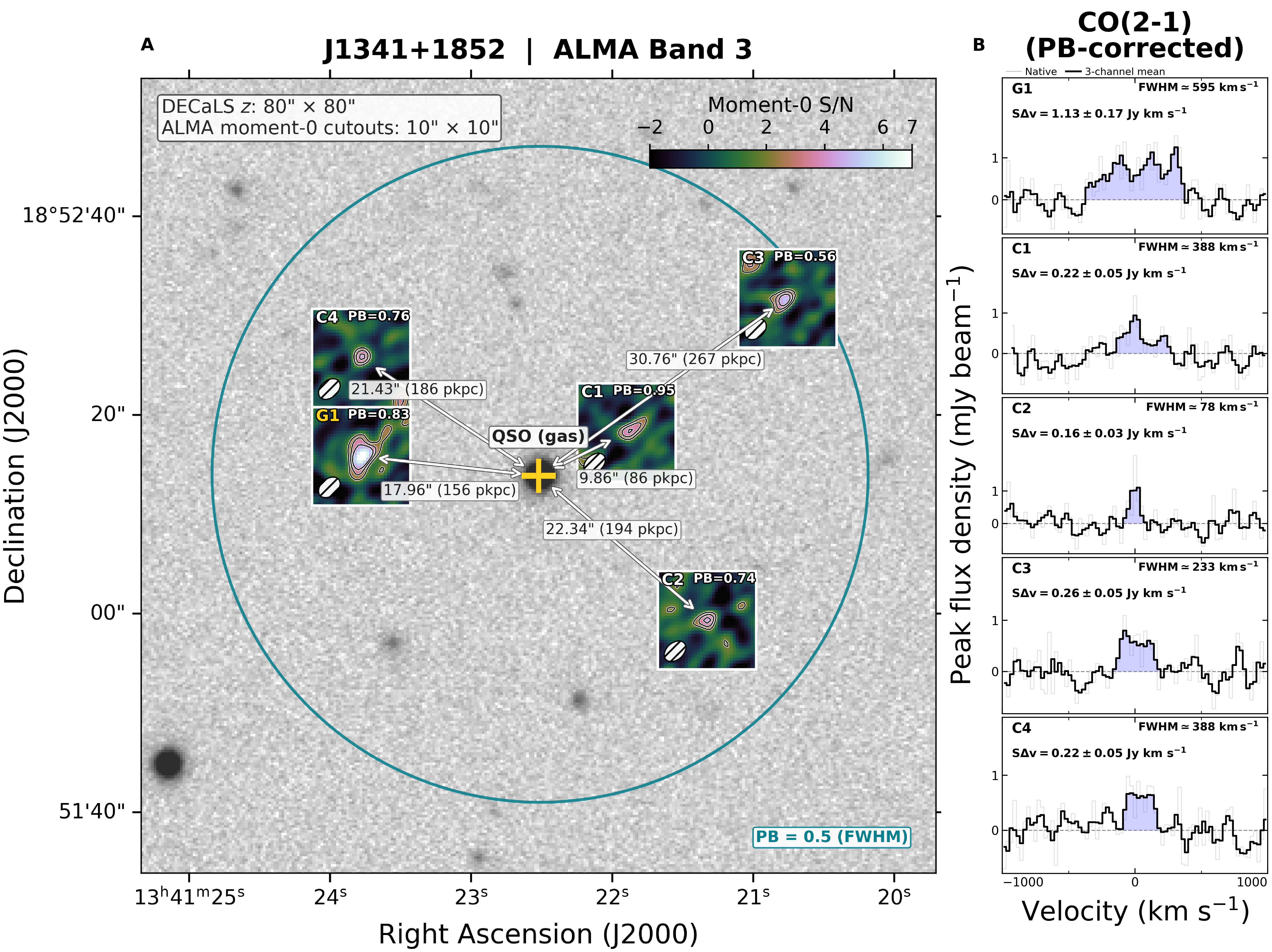}
\caption{\textbf{Galaxy environment and CO spectra of J1341+1852.} (\textbf{A}) DECaLS $z$-band image \citep{Dey2019} with the ALMA footprint and moment-0 cutouts. The cross marks the quasar. G1 lies 156~kpc away in projection. C1--C4 remain candidates. (\textbf{B}) Primary-beam-corrected spectra at native resolution (grey) and smoothed over three channels (black; approximately 78~\kms). Shading marks the integration intervals. Velocities are relative to $z=1.5441$.}
\label{fig:alma_environment}
\end{figure*}

We searched the continuum-subtracted cube with \textsc{LineSeeker} before primary-beam correction, restricting the search to primary-beam responses above 0.5 \citep{GonzalezLopez2017,GonzalezLopez2019}. The strongest negative peak had a matched-filter signal-to-noise ratio of 5.2. We adopted a threshold of 5.5, above which no negative peaks were found. G1 lies 156~kpc from the quasar sightline in projection (Figure~\ref{fig:alma_environment}) and reaches a matched-filter signal-to-noise ratio of 10.1. Its aperture-integrated flux is $1.13\pm0.17~\mathrm{Jy~km~s^{-1}}$ ($6.6\sigma$), spanning approximately 800~\kms. Four weaker candidates, C1--C4, remain unconfirmed. C1 and C4 exceed a signal-to-noise ratio of 4.5 in multichannel filters, with reliability assessed against the negative peaks. At the absorber redshift, a \textsc{Bagpipes} fit to G1's spectral energy distribution gives $\log(M_\star/M_\odot)=11.31^{+0.10}_{-0.11}$ (Figure~\ref{fig:g1_sed}) \citep{Carnall2018}.

The main alternative identification is CO(3--2) at $z\simeq2.8$. Within the adopted $0.95~\mathrm{arcmin^2}$ area and $\pm500$~\kms~window, the CO(3--2) luminosity function predicts $1.7\times10^{-3}$ sources at least as luminous as G1 under this interpretation \citep{Decarli2019}. The corresponding Poisson probability of an unrelated source is $0.2\%$. This low interloper probability and the velocity agreement favor CO(2--1) at $z=1.5441$. G1 then has $L'_{\rm CO(2-1)}\simeq3.5\times10^{10}~\mathrm{K\,km\,s^{-1}\,pc^2}$. Adopting $r_{21}=0.8$ and $\alpha_{\rm CO}=4.36~M_\odot\,(\mathrm{K\,km\,s^{-1}\,pc^2})^{-1}$ gives $M_{\rm mol}\simeq1.9\times10^{11}~M_\odot$, including helium \citep{CarilliWalter2013,Bolatto2013}.

\section{Analysis and Results}
\label{sec:analysis}
\label{sec:methods}

\subsection{Gas-phase Absorption-line Fitting}
\label{subsec:abs}

\begin{figure*}[tp]
\centering
\includegraphics[width=\linewidth]{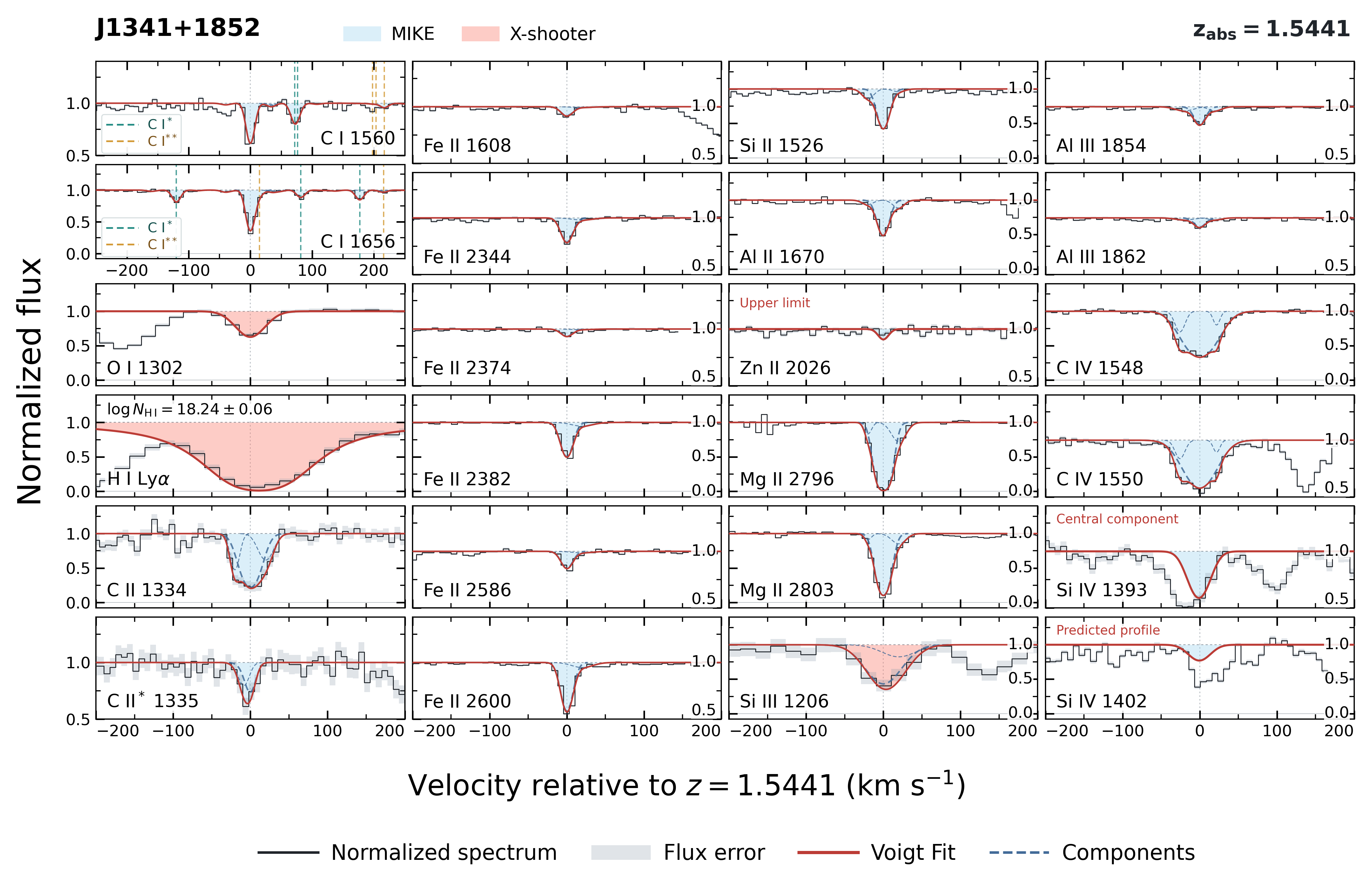}
\caption{\textbf{Absorption profiles of J1341+1852.} MIKE and X-shooter \hi~and metal-line spectra (black) with Voigt-profile models (red). Velocities are relative to $z=1.5441$.}
\label{fig:absorption}
\end{figure*}

The X-shooter observations and initial abundance analysis were presented by \citet{zou20}. The earlier single-component fits yielded a large \cii~column even at $b=8$~\kms, contributing to the strong carbon enhancement inferred relative to Fe. We reanalysed the X-shooter profiles together with the higher-resolution ($R\simeq40\,000$) MIKE spectra using \textsc{VoigtFit} \citep{Krogager2018}, fitting individual velocity components and explicitly accounting for the ground-state and excited fine-structure transitions (see Figure~\ref{fig:absorption}). We began with the \ci~multiplets, tying the Doppler parameter of each velocity component across \ci, \ci$^\ast$~and \ci$^{\ast\ast}$. A coarse search over $b=4$--15~\kms, followed by a grid with 0.1~\kms~spacing, placed the minimum near $b=8.3$~\kms, with an adopted central-component value of 8.32~\kms. Narrower and broader alternatives reproduce the profiles less well. Residuals around the $\lambda1560$ and $\lambda1656$ complexes required two additional components at approximately $-40$ and $+35$~\kms. We then fitted the other ions with a central component and added components near $-20$ and $+20$~\kms~where required. The high-ion profiles are better reproduced by this latter structure than by the \ci~velocity template. The integrated abundance ratios are summarized in Table~\ref{tab:j1341_dust_abundances}, and the component measurements are listed in Table~\ref{table:j1341_components_adopted_ci_cii_test}. The measured $\log N_{\rm HI}=18.24\pm0.06$ places the absorber well below the classical damped Ly$\alpha$ (DLA) threshold \citep{wolfe05}. This is unusual because \ci~selection generally identifies dusty, shielded gas with much higher neutral or molecular columns \citep{ledoux15,noterdaeme18}. Neutral carbon can be ionized by photons below the hydrogen ionization threshold, so shielding by \hi~alone cannot explain its survival. Partial-coverage tests retain this low column (Section~\ref{subsec:coverage}).

The Doppler parameters include thermal and non-thermal broadening, with $b^2=b_{\rm th}^2+b_{\rm turb}^2$. As a broadening sensitivity test, at $T=2500$~K the thermal widths are 1.86, 1.61, 1.22 and 0.86~\kms~for C, O, Si and Fe, respectively. These are smaller than the fitted low-ion widths. Repeating the low-ion fits with widths fixed to the central \ci~value changed the reported column densities by no more than 0.2 dex.

\subsection{Photoionization Modelling}
\label{subsec:CLOUDY}

The low neutral-hydrogen column and coexistence of neutral carbon with higher-ionization species require modelling of the absorber's ionization and excitation structure. We used \textsc{CLOUDY} v25.00 to investigate the cold and ionized gas and test whether the observed ionic columns can be reproduced with solar relative abundances \citep{Ferland2017,gunasekera25}. We complemented these calculations with the Meudon photodissociation-region (PDR) code to model carbon fine-structure excitation and molecular chemistry in the cold phase \citep{LePetit2006}. Both codes treat the gas as plane-parallel slabs and calculate ionization, excitation and chemical balance with radiative transfer, under the respective assumptions described below.

\subsubsection{Cold-phase Models}
\label{subsec:cold_cloudy}

\begin{figure*}[tp]
\centering
\makebox[0pt][r]{\raisebox{-\height}{\textbf{A}}\hspace{4pt}}%
\raisebox{-\height}{\includegraphics[width=0.95\linewidth,height=0.39\textheight,keepaspectratio]{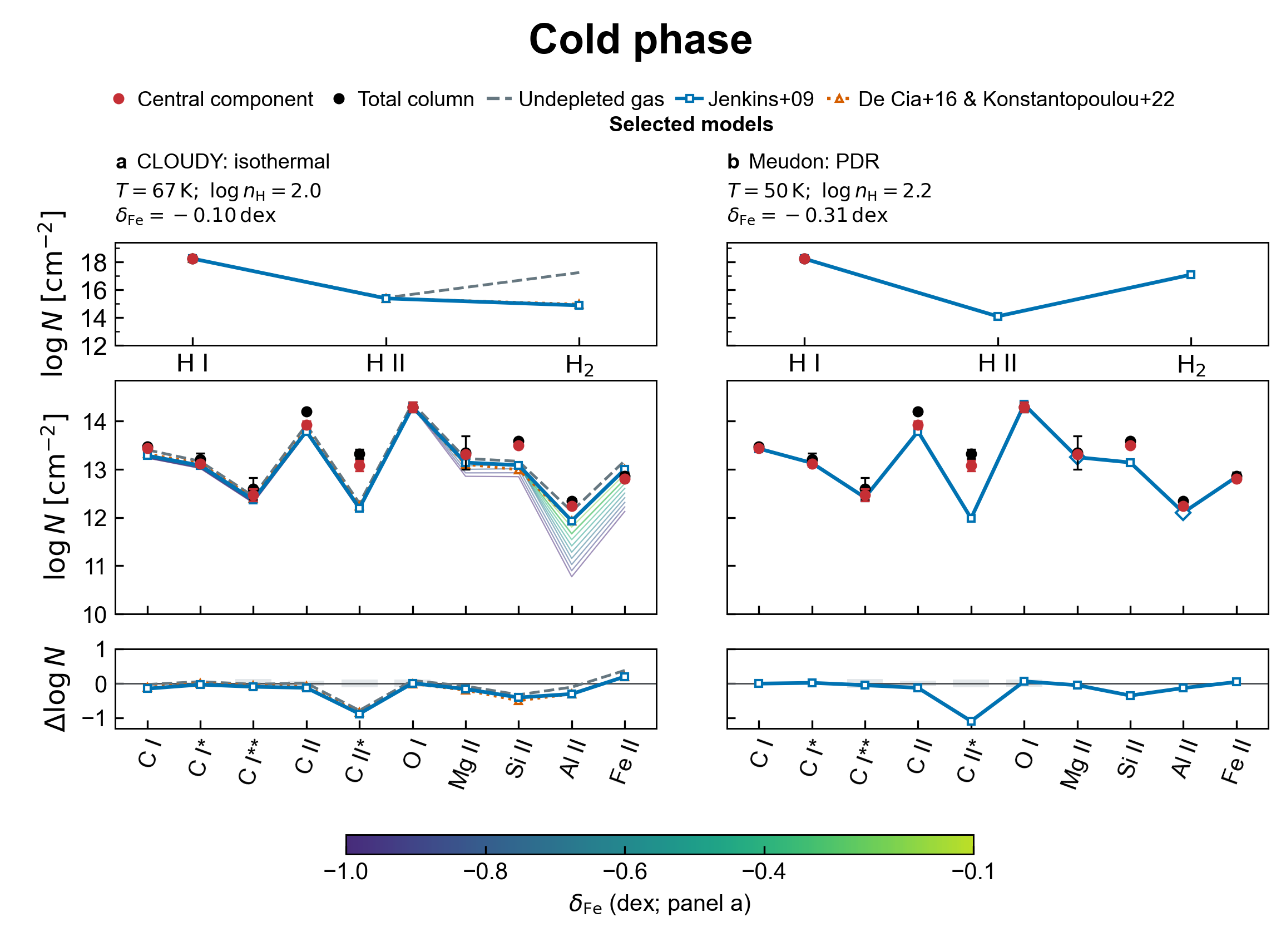}}

\par\smallskip

\makebox[0pt][r]{\raisebox{-\height}{\textbf{B}}\hspace{4pt}}%
\raisebox{-\height}{\includegraphics[width=0.95\linewidth,height=0.39\textheight,keepaspectratio]{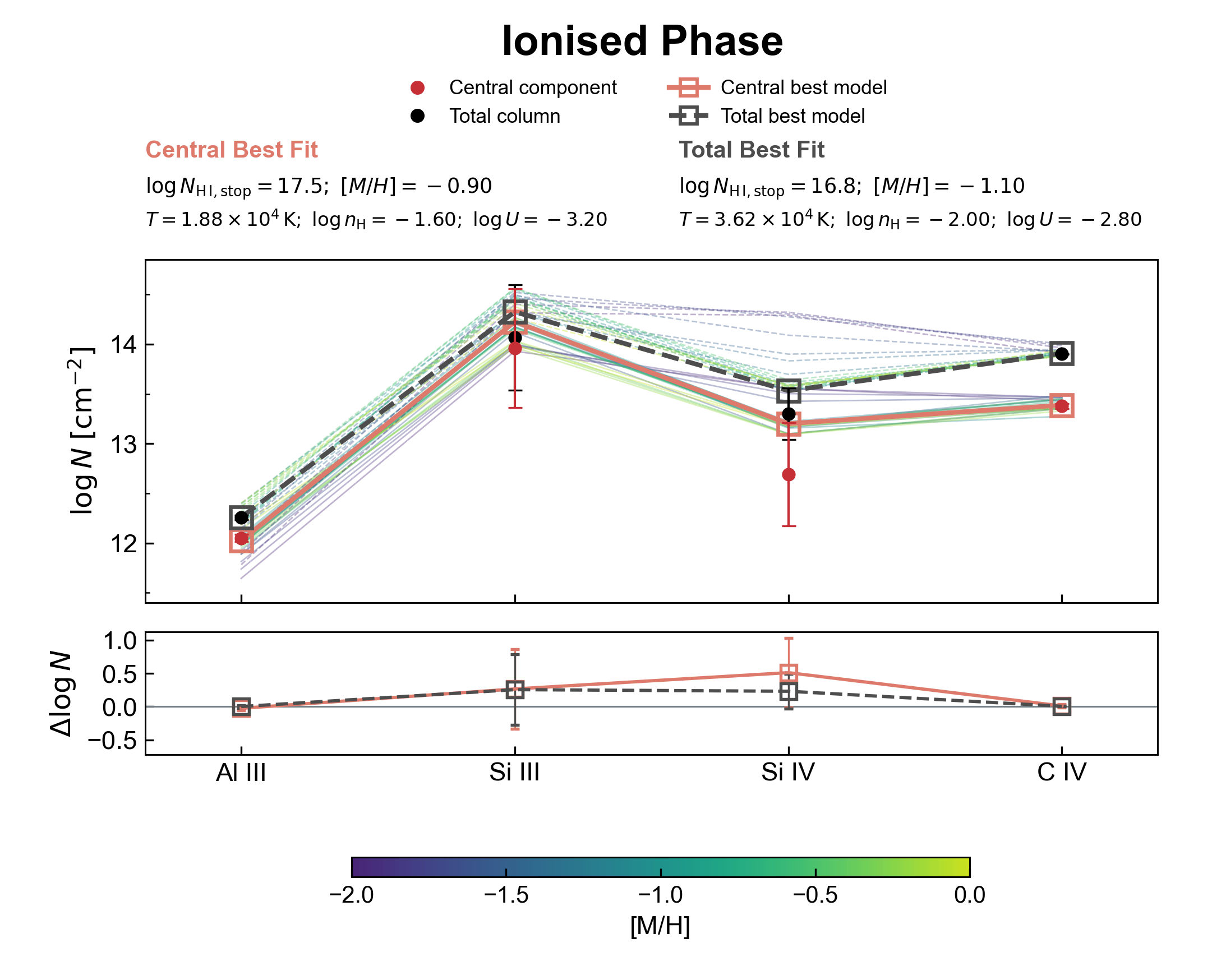}}

\caption{\textbf{Cold and ionized gas models.} (\textbf{A}) \textsc{CLOUDY} and Meudon cold-phase predictions compared with central (red) and total (black) columns, with $1\sigma$ errors. Curves show undepleted and depleted gas \citep{Jenkins2009,DeCia2016,konstantopoulou22} at $[\mathrm{M/H}]=-0.64$ and $\log N_{\rm HI}=18.24$. Ionized and molecular hydrogen columns are predictions. (\textbf{B}) \textsc{CLOUDY} models fitted to the higher ions. The calculations use different radiation fields and selection criteria, with cold and ionized phases fitted separately (Section~\ref{subsec:CLOUDY}).}
\label{fig:CLOUDY}
\end{figure*}

No tested single-cloud model reproduced the full ionic pattern (Appendix~\ref{subsec:single_phase}; Figure~\ref{fig:isobaric}). We therefore modelled the cold and ionized gas separately. The cold-phase tests used isothermal \textsc{CLOUDY} and independent Meudon models at $[\mathrm{M/H}]=-0.64$ and $\log N_{\rm HI}=18.24$. The \textsc{CLOUDY} fit statistic uses the central-component columns of the three \ci~levels, the two \cii~levels, and \oi, \sii, \alii~and \feii. We show saturated \mgii~and the integrated columns for comparison, while fitting the central-component diagnostics (Figure~\ref{fig:CLOUDY}). The \ci~populations constrain excitation through collisions, direct radiative excitation and ultraviolet pumping \citep{silva02}, while the level-summed \ci/\cii~ratio also depends on the incident spectrum and ionization balance. These excitation and ionization diagnostics constrain the gas conditions under the assumed radiation field. 

The cold \textsc{CLOUDY} models included molecular chemistry and cosmic rays, with dust tied to the adopted depletion sequence. The radiation field combined a filtered Khaire--Srianand (KS19) metagalactic background \citep{khaire19}, $10^{-4}$ times the standard Draine field and the cosmic microwave background at $z=1.5441$. The \hi~cosmic-ray ionization rate was $2\times10^{-15}\,\mathrm{s^{-1}}$. The filtering and stellar far-ultraviolet field are prescribed model inputs. 

An initial constant-density thermal-balance calculation at $n_{\rm H}=100\,\mathrm{cm^{-3}}$ yielded $T=67.4$~K. The 10~K stopping temperature was a numerical termination criterion. At the same density, we subsequently tested prescribed temperatures of 24 and 67~K and varied $\delta_{\rm Fe}$ from 0 to $-1.0$ dex in 0.1-dex steps, additionally sampling $-0.31$ dex. The selected isothermal model has $T=67$ K and $\delta_{\rm Fe}=-0.10$ dex but underpredicts \cii$^\ast$, \sii~and \alii. It predicts molecular hydrogen with $\log[N(\mathrm{H_2})/\mathrm{cm^{-2}}]=14.88$. A shielded constant-pressure control at $\log[(P_{\rm gas}/k)/(\mathrm{K\,cm^{-3}})]=3.83$ favoured undepleted gas and recovered an \hi~weighted harmonic temperature of 66.4~K, with $1.968\leq\log n_{\rm H}\leq1.994$ through the slab. The density varies over this range through the slab, while the ionic discrepancies persist.

The Meudon PDR models tested carbon excitation and molecular chemistry under two-sided illumination \citep{LePetit2006}. We initially explored $T=10$--200~K in 10-K steps, $0\leq\log n_{\rm H}\leq3$ and Jenkins depletions over $-0.6\leq\delta_{\rm Fe}\leq0$ dex in 0.1-dex steps, with additional sampling at $\delta_{\rm Fe}=-0.31$ dex. Gas abundances and dust content varied together along the depletion sequence. The selected calculation adopts $4.5\times10^{-3}$ times the Mathis radiation field per face \citep{Mathis1983}, $R_V=2.74$ and a cosmic-ray ionization rate of $5\times10^{-17}\,\mathrm{s^{-1}}$ per H$_2$. The total hydrogen column was adjusted to reproduce the adopted \hi~column at $[\mathrm{M/H}]=-0.64$. The selection statistic uses the three central-component \ci~level populations and the \feii~column. The best sampled model has $T=50$~K, $\log n_{\rm H}=2.20$ ($n_{\rm H}\simeq158\,\mathrm{cm^{-3}}$) and $\delta_{\rm Fe}=-0.31$ dex. It predicts $\log N(\mathrm{H_2})=17.09$, a mean electron density of $0.0191\,\mathrm{cm^{-3}}$ and $A_V\simeq2.02\times10^{-5}$~mag. We use the remaining ionic columns as comparison diagnostics. 

Assigning the adopted \hi~column to the cold phase and neglecting its ionized hydrogen gives an effective occupied path length $L_{\rm cold}\simeq[N(\mathrm{H\,I})+2N(\mathrm{H_2})]/n_{\rm H}\simeq4.1\times10^{-3}$~pc. This is the summed path length through the intercepted cold material. In a clumpy structure, the enclosing absorber can be much larger. 

\subsubsection{Ionized-phase Models}
\label{subsec:ionized}

For the ionized phase, we used constant-density \textsc{CLOUDY} models with self-consistent thermal balance to fit the intermediate and high ions and inspect their associated low-ion contribution. We varied density, the stopping column over $14.0\leq\log N_{\rm HI,stop}\leq18.0$, and metallicity over $-2.0\leq[\mathrm{M/H}]\leq+1.0$. We fitted \civ, \siii~and \aliii~using central and total columns separately. We include the \siiv~measurement only in the central-component fit (Table~\ref{table:j1341_components_adopted_ci_cii_test}). The selected central-component model has $\log N_{\rm HI,stop}=17.0$, $[\mathrm{M/H}]=-0.9$, $\log n_{\rm H}=-1.9$ and $T=2.67\times10^4$ K. The selected total-column model has $\log N_{\rm HI,stop}=16.8$, $[\mathrm{M/H}]=-1.1$, $\log n_{\rm H}=-2.0$ and $T=3.62\times10^4$ K. These higher-ion solutions are warmer and less dense than the cold models. We fit the cold and ionized phases independently. The tested solar-scaled ionized models retain a \cii~excess. We examine the low-ion discrepancies and dust depletion in Section~\ref{subsec:dust_tests}.

\subsection{Gas-phase Relative Abundances}
\label{subsec:abundances}
\label{subsec:abundance_measurements}
We derive $[\mathrm{O/H}]=-0.64\pm0.12$ from the central-component \oi/\hi~ratio under the ionization assumptions in Section~\ref{subsec:CLOUDY}. Carbon includes the three \ci~and two \cii~fine-structure levels, while O, Si, Al and Fe use the reported low-ion columns.

The integrated ionic columns give $[\mathrm{Si/O}]=+0.48\pm0.10$ and $[\mathrm{C/O}]=+0.33\pm0.10$, approximately three and two times the solar ratios (Table~\ref{tab:j1341_dust_abundances}). Carbon is also enhanced relative to iron, with $[\mathrm{C/Fe}]=+0.56\pm0.08$. If we adopt only the central component, the ten gas-phase metal-to-metal ratios differ from the integrated values by at most 0.22 dex, while Si/O changes by only 0.09 dex. The silicon enhancement therefore does not depend on integrating the full absorption profile.

The integrated ratios characterize the full absorption complex. Ionization and depletion tests are presented in Sections~\ref{subsec:CLOUDY} and \ref{subsec:dust_tests}. Zn~{\sc ii} is undetected, and the low-ion columns lie near the low-column end of the UVES \ci~sample \citep{noterdaeme18}.

\begin{table}[!t]
\centering
\caption{\textbf{Integrated ionic abundance ratios and illustrative dust corrections.}\label{tab:j1341_dust_abundances}}
\footnotesize
\setlength{\tabcolsep}{2pt}
\begin{tabular}{@{}l*{5}{c}@{}}
\hline
& Gas phase & \multicolumn{2}{c}{Jenkins09$^{a}$} & \multicolumn{2}{c}{DeCia16 + K22$^{b}$} \\
Ratio & & $\delta_{\rm Fe}=-0.10$ & $-0.31$ & $\delta_{\rm Fe}=-0.10$ & $-0.31$ \\
\hline
$[\mathrm{O/H}]$ & $-0.64 \pm 0.12$ & $-0.64$ & $-0.64$ & $-0.63$ & $-0.59$ \\
$[\mathrm{C/H}]$ & $-0.31 \pm 0.07$ & $-0.27$ & $-0.25$ & $-0.30$ & $-0.29$ \\
$[\mathrm{C/O}]$ & $+0.33 \pm 0.10$ & $+0.37$ & $+0.39$ & $+0.32$ & $+0.31$ \\
$[\mathrm{Si/O}]$ & $+0.48 \pm 0.10$ & $+0.48$ & $+0.48$ & $+0.56$ & $+0.65$ \\
$[\mathrm{C/Fe}]$ & $+0.56 \pm 0.08$ & $+0.50$ & $+0.31$ & $+0.47$ & $+0.27$ \\
$[\mathrm{O/Fe}]$ & $+0.23 \pm 0.12$ & $+0.13$ & $-0.08$ & $+0.14$ & $-0.03$ \\
$[\mathrm{Si/Fe}]$ & $+0.71 \pm 0.08$ & $+0.61$ & $+0.40$ & $+0.70$ & $+0.62$ \\
$[\mathrm{Mg/Fe}]$ & $+0.38 \pm 0.35$ & $+0.28$ & $+0.07$ & $+0.32$ & $+0.22$ \\
$[\mathrm{Al/Fe}]$ & $+0.52 \pm 0.07$ & $+0.54$ & $+0.61$ & $+0.54$ & $+0.61$ \\
$[\mathrm{Si/Al}]$ & $+0.19 \pm 0.01$ & $+0.07$ & $-0.21$ & $+0.17$ & $+0.01$ \\
$[\mathrm{O/Al}]$ & $-0.29 \pm 0.10$ & $-0.41$ & $-0.69$ & $-0.39$ & $-0.64$ \\
$[\mathrm{Mg/Al}]$ & $-0.14 \pm 0.34$ & $-0.26$ & $-0.54$ & $-0.22$ & $-0.39$ \\
\hline
\end{tabular}
\par\smallskip
\begin{minipage}{\linewidth}
\footnotesize
\textit{Note.} Gas-phase errors also apply to corrected values, calculated as $[X/Y]_{\rm int}=[X/Y]_{\rm gas}-\delta_X+\delta_Y$ at fixed depletion coefficients.
$^{a}$Jenkins sequence extrapolated to $F_*<0$, with positive depletions set to zero.
$^{b}$Updated constant-$\alpha$ DLA sequence. Both adopt the updated Al relation \citep{Jenkins2009,DeCia2016,konstantopoulou22}.
Carbon sums the \ci~and \cii~fine-structure levels. Errors assume independent columns and exclude depletion, continuum, ionization and calibration systematics. Ratios sharing an element are correlated.
The \oi~and \hi~columns refer to the central component; other columns are integrated over the fitted complex.
Table~\ref{table:j1341_components_adopted_ci_cii_test} describes the fixed-width \cii~fit and \mgii~saturation. The Zn upper limit applies to the central component.
\end{minipage}
\end{table}

\subsection{A massive-star enrichment signature}
\label{subsec:stellar_yields}

\begin{figure*}[htbp]
\centering
\makebox[0pt][r]{\raisebox{-\height}{\textbf{A}}\hspace{4pt}}%
\raisebox{-\height}{\includegraphics[width=0.9\linewidth]{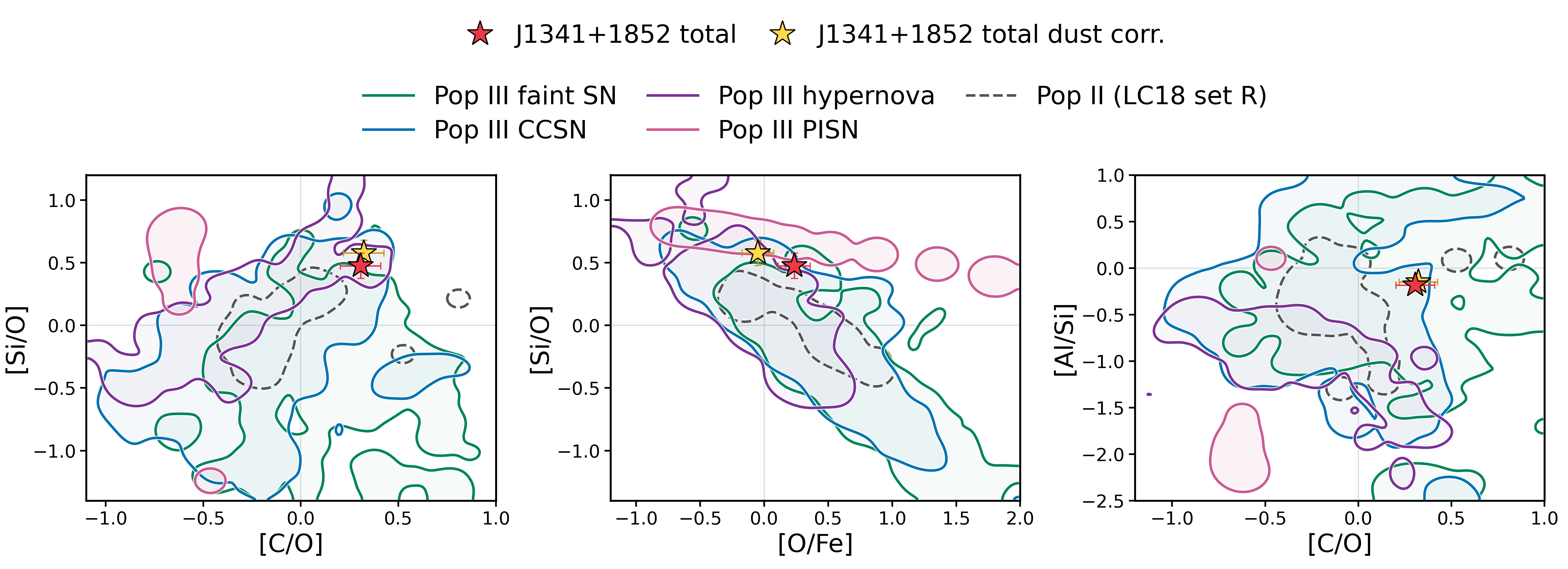}}\par\medskip
\makebox[0pt][r]{\raisebox{-\height}{\textbf{B}}\hspace{4pt}}%
\raisebox{-\height}{\includegraphics[width=0.9\linewidth]{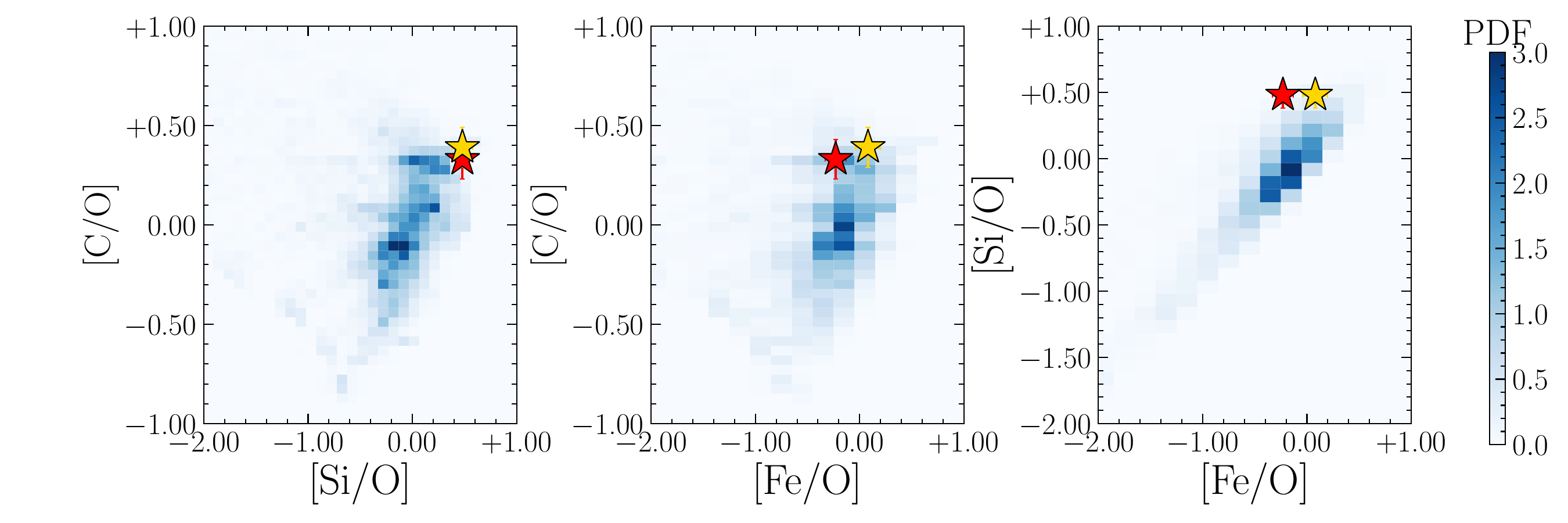}}
\caption{\textbf{Stellar-yield comparisons for the integrated abundance pattern.} (\textbf{A}) Individual Pop~III (solid) and Pop~II (dashed) yield distributions \citep{HegerWoosley2010,HegerWoosley2002,LimongiChieffi2018}. Red and yellow stars show gas-phase ratios before and after a Jenkins depletion correction with $\Delta_{\rm Fe}=-\delta_{\rm Fe}=+0.31$ dex \citep{Jenkins2009}. Error bars show $1\sigma$ measurement errors and exclude depletion uncertainty. Contours show the density of smoothed, equally weighted yield grids without IMF averaging. (\textbf{B}) Stochastic abundance distributions for enrichment by a finite number of massive stars \citep{welsh19}.}
\label{fig:stellar_model}
\end{figure*}

We compare the integrated abundance pattern with stellar yields, using the central-component pattern to assess sensitivity to component selection. The framework of \citet{Vanni2024} combines a Pop~III supernova with later Pop~II contributions averaged over an initial mass function (IMF). Our plotted comparison instead samples individual yields. It uses the zero-metallicity HW10 grid with progenitor masses of $10$--$100~M_\odot$, explosion energies of 0.3--10 B, where $1~\mathrm{B}=10^{51}$ erg, and different mixing fractions \citep{HegerWoosley2010}. The pair-instability grid covers helium-core masses of $65$--$130~M_\odot$, corresponding approximately to initial masses of $140$--$260~M_\odot$ \citep{HegerWoosley2002}. The Pop~II comparison uses non-rotating LC18 set-R yields with initial masses of $13$--$120~M_\odot$ and $[\mathrm{Fe/H}]=-3$ to 0 \citep{LimongiChieffi2018}. Smoothed two-dimensional contours show the sampled individual-model loci without IMF averaging (Figure~\ref{fig:stellar_model}A). The integrated pattern overlaps Pop~III core-collapse and hypernova yields, as well as parts of the Pop~II distributions. 

The stochastic models of \citet{welsh19} describe enrichment by a finite number of massive Pop~III stars, $N_\star$, drawn from a progenitor mass distribution, with explosion energy $E_{\rm exp}$, IMF slope and mixing parameter $f_{\rm He}$ (Figure~\ref{fig:stellar_model}B). Both the gas-phase and dust-corrected ratios lie toward the carbon- and silicon-rich end of the predicted distributions. Agreement is closest in C/O--Si/O, while projections involving Fe/O retain offsets. The model distributions depend jointly on the number of enriching stars and the IMF. Within this framework, a preference for fewer than three enriching stars may indicate early enrichment \citep{welsh2024}. Here we compare the integrated ratios with the predicted abundance distributions for few-star enrichment. Additional illustrative mixtures are compared in Figure~\ref{fig:odd-even}.

\section{Discussion}
\label{sec:discussion}

\subsection{Partial Coverage and Dust Depletion}
\label{subsec:robustness}

\label{subsec:coverage}

We tested partial coverage because the absorber Ly$\alpha$ profile falls on the quasar Ly$\beta$/O~{\sc vi} emission complex. The normalized flux was modelled as $F=(1-C_f)+C_f\exp(-\tau)$. Assuming a common non-thermal width for neutral carbon and hydrogen, the measured \ci~width predicts \hi~widths of 10.36~\kms~at 2500~K and 14.89~\kms~at $10^4$~K. Both fits give $\log N_{\rm HI}\simeq18.26$ and $C_f\simeq0.93$--0.94, consistent with the fiducial column of $\log N_{\rm HI}=18.24\pm0.06$. We also inspected curves of growth for all ions. The weaker \feii~lines lie near the linear regime, whereas \mgii~lines show strong saturation. The \oi~$\lambda1302$ and \cii~$\lambda1334$ columns are more sensitive to saturation. Deblended equivalent widths provide an internal model-consistency check.

\label{subsec:dust_tests}

Dust depletion is defined by $\delta_X=\log_{10}[(X/H)_{\rm gas}/(X/H)_{\rm intrinsic}]$, with negative values denoting incorporation into grains. We test empirical relations calibrated in the Milky Way and damped \lya~absorbers as alternative prescriptions for this LLS \citep{Jenkins2009,DeCia2016,konstantopoulou22}. The Jenkins relation is extrapolated to negative $F_*$ and supplemented by the updated Al relation. Positive depletion extrapolations are capped at zero, and the grain mixture is scaled to the total depleted metal mass rather than matched element by element. The parameter $\delta_{\rm Fe}$ sets the normalization. Non-Fe low ions favor $\delta_{\rm Fe}\simeq-0.10$ dex, whereas \feii~alone favors approximately $-0.30$ dex, for the adopted radiation field and fitted ions.

Table~\ref{tab:j1341_dust_abundances} uses two illustrative amplitudes, $\delta_{\rm Fe}=-0.10$ and $-0.31$ dex. At fixed ionization corrections, $[X/Y]_{\rm intrinsic}=[X/Y]_{\rm gas}-\delta_X+\delta_Y$. Applying this relation at fixed depletion coefficients preserves the enhanced integrated C/O and Si/O ratios and reduces C/Fe to 1.9--3.2 times solar. 

The selected isothermal calculation approximately reproduces \oi~but underpredicts \sii~and \alii~by 0.41 and 0.31 dex at solar relative abundances. These ions dominate the Si and Al populations in that slab. Within this slab, ionization changes cannot supply the missing columns at fixed total hydrogen column and elemental abundances. Increasing depletion to match \feii~does not remove the discrepancies. The smaller \cii~residual is comparable to its measurement uncertainty, while the \cii$^\ast$~mismatch concerns excitation and phase structure. These tests support a non-solar abundance pattern that Fe depletion alone cannot explain.

\subsection{Comparison with metal-poor gas and galaxies}

\begin{figure*}
\centering
\includegraphics[width=0.85\linewidth,height=0.50\textheight,keepaspectratio]{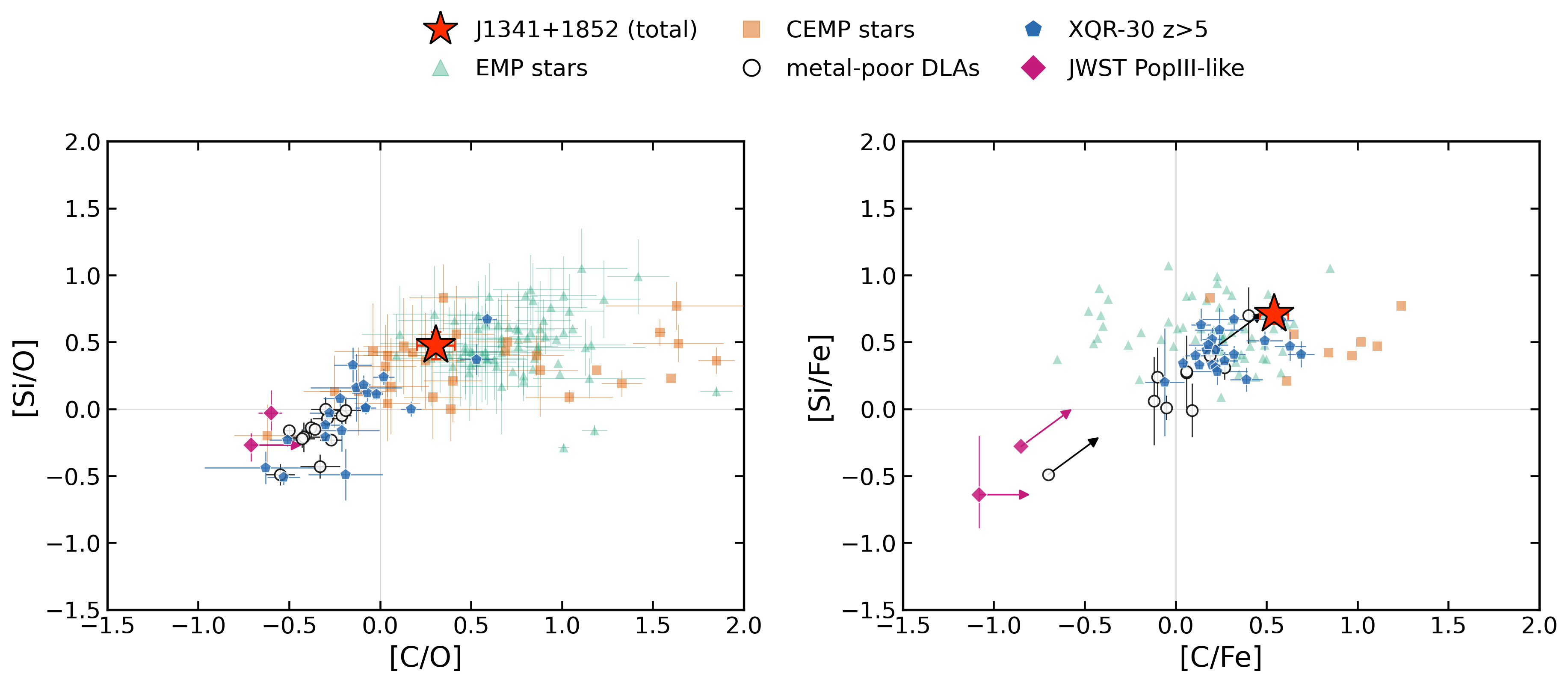}
\caption{\textbf{Comparison with metal-poor stars and gas.} Red stars show the integrated ionic abundance ratios of J1341+1852. Comparison samples include EMP and CEMP stars, metal-poor DLAs and high-redshift absorbers. EMP denotes $[\mathrm{Fe/H}]<-3$; CEMP denotes carbon-enhanced metal-poor stars. Magenta diamonds show JWST galaxies \citep{Isobe2026,Watanabe2026,Nakane2024,nakajima26}. Their abundances are primarily nebular, except for GN-z11 Fe, inferred from the stellar UV continuum.}
\label{fig:gas-stars-comparison}
\end{figure*}

Figure~\ref{fig:gas-stars-comparison} compares the integrated abundance estimates with metal-poor stars, absorption-selected gas and chemically young JWST galaxies. The SAGA sample includes metal-poor stars ($[\mathrm{Fe/H}]<-1$), their extremely metal-poor (EMP) subset ($[\mathrm{Fe/H}]<-3$), and the separately classified carbon-enhanced metal-poor (CEMP) population \citep{Suda2008}. Gas samples comprise metal-poor DLAs, near-pristine absorbers and $z>5$ CGM and IGM absorbers from E-XQR-30 \citep{Fumagalli2011,Saccardi2023,Sodini2024,Welsh2022,Welsh2023,zou24,Davies2023}. JWST comparisons include LAP1-B \citep{nakajima26}, GN-z11 \citep{Nakane2024} and nitrogen-rich galaxies at $z\sim6$--12 \citep{Watanabe2026}. The galaxy measurements mainly trace ionized gas, whereas the GN-z11 Fe abundance comes from the stellar ultraviolet continuum. These comparisons place the abundance pattern in the context of stellar, absorption-line and nebular measurements.

The total abundance pattern in the cold phase of J1341+1852 overlaps parts of the metal-poor stellar distributions, while its Si/O exceeds that of much of the absorber comparison sample, which includes circumgalactic gas at the end of reionization and metal-poor damped Ly$\alpha$ systems at $z=2$--5 (Fig.~\ref{fig:gas-stars-comparison}). The aluminum abundance further favors core-collapse and hypernova enrichment over a pure pair-instability origin from progenitors of approximately $140$--$260\,M_\odot$ \citep{HegerWoosley2002,Vanni2024}. The Al/Si ratio is similar to that of the Al-enhanced, extremely metal-poor star LAMOST J2217+2104, whose abundance pattern favors massive-star supernova enrichment \cite{aoki18}.

\subsection{Comparison with other \ci~absorber counterparts}
\label{sec:comparison_cig}

\begin{figure}[htbp]
\centering
\includegraphics[width=\linewidth]{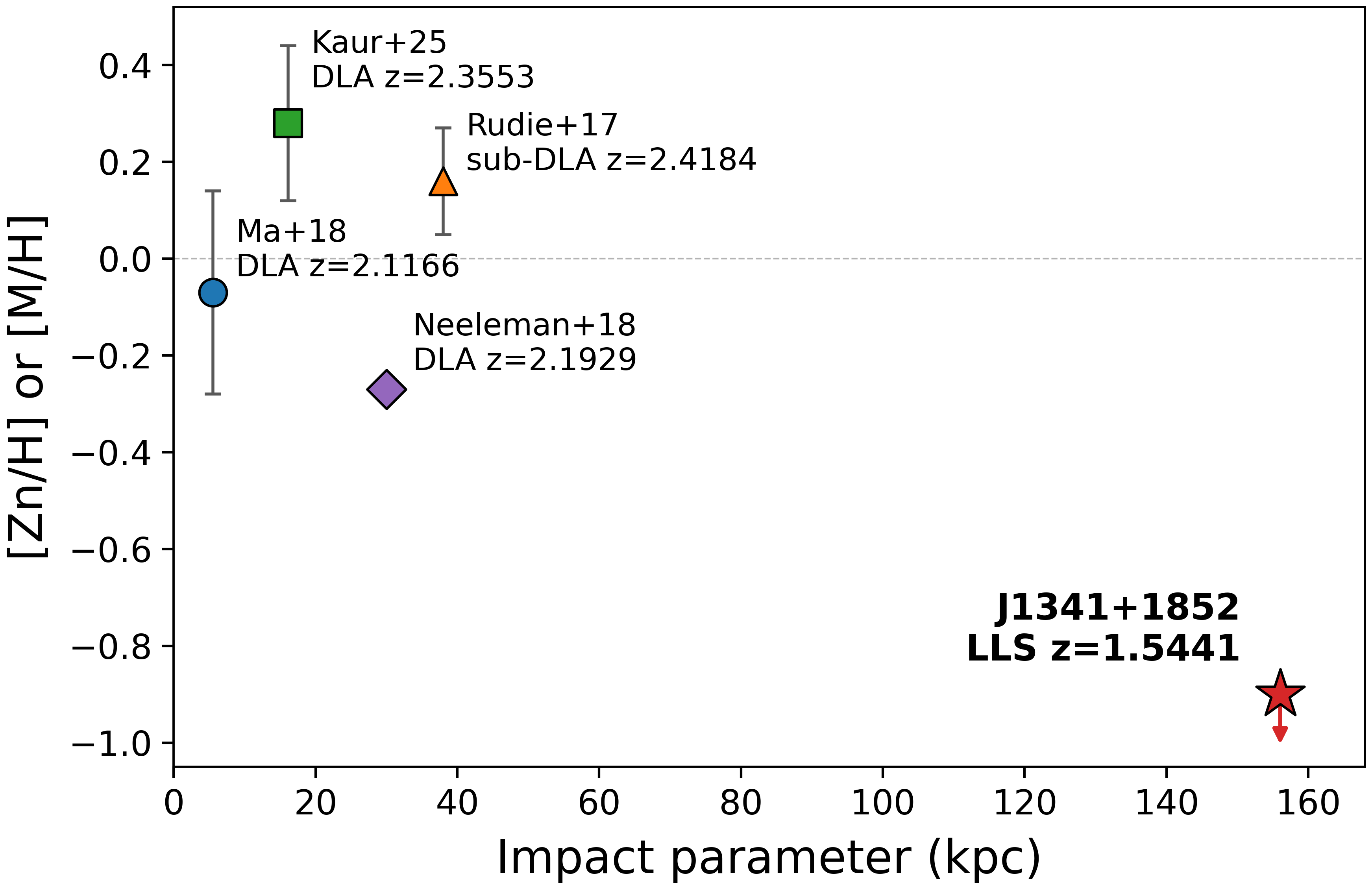}
\caption{\textbf{Metallicity and projected separation of \ci~counterparts.} Literature systems are metal-enriched DLAs or sub-DLAs \citep{ma18,rudie17,neeleman18,kaur25}. J1341+1852 is a lower-metallicity LLS, 156~kpc from the massive CO-emitting galaxy G1. A fainter, closer counterpart remains possible.}
\label{fig:ci_counterparts}
\end{figure}

The four literature counterparts used here are associated with metal-enriched DLAs or sub-DLAs at $z\sim2.1$--2.4, with near-solar or supersolar metallicities and projected separations of approximately 5--40 kpc \citep{ma18,rudie17,neeleman18,kaur25}. The 2175~\angstromunit~absorber host has $M_\star\simeq(3$--$7)\times10^{10}~M_\odot$, and the J1439+1117 host has $\log(M_\star/M_\odot)=10.74$ \citep{ma18,rudie17}. The two CO-detected hosts contain molecular-gas reservoirs of order $10^{11}~M_\odot$ \citep{neeleman18,kaur25}. J1341+1852 extends this comparison to a lower-metallicity LLS at a projected separation of 156~kpc from G1 (Figure~\ref{fig:ci_counterparts}). The 156~kpc projected separation is consistent with an outer-halo setting around G1. A fainter, closer galaxy remains an alternative counterpart.

\subsection{Comparison with cosmological simulations}
\label{subsec:simulation}

We searched the TNG50-1/SALSA mock gas and galaxy library at $z=1.5$ for the observed combination of neutral carbon and weak low-ion absorption \citep{salsa}. Of $10^6$ random mock sightlines, 822 match the observed \ci~$\lambda1560$ and $\lambda1656$ equivalent widths within $3\sigma$. We stacked the spectra of these 822 sightlines. The stacked Ly$\alpha$ equivalent width is 17.19~\angstromunit, compared with $0.76\pm0.08$~\angstromunit~for J1341+1852 (Table~\ref{table:j1341_salsa_ci_stack}). The stacked \cii, \oi~and \sii~lines are also substantially stronger than observed (Table~\ref{table:j1341_salsa_ci_stack}). The stronger stacked absorption is consistent with higher-column, DLA-like gas.

A separate relaxed selection required the equivalent widths of both \ci~multiplets and the \cii~$\lambda1334$, \oi~$\lambda1302$ and \sii~$\lambda1526$ transitions to lie between 0.5 and 2.0 times the observed values. Only sightlines 189432 and 57444 satisfy this criterion, corresponding to $2\times10^{-6}$ of the $10^6$ mock sightlines searched. Their \ci~$\lambda1560$ equivalent widths are 0.074 and 0.059~\angstromunit, compared with the observed 0.077~\angstromunit~(Figure~\ref{fig:tng}). However, their Ly$\alpha$ equivalent widths are 6.71 and 5.11~\angstromunit, compared with $0.76\pm0.08$~\angstromunit, and their \civ~$\lambda1548$ absorption is approximately four times stronger than observed. The selected metal-line combination is therefore rare within this mock sample, and neither candidate reproduces the complete absorber.

As a separate incidence check, 927 sightlines contain \ci~$\lambda1560$ absorption with $W_r>0.4$~\angstromunit. Treating each sightline as one full comoving-box traversal gives a total redshift path of $\Delta z=27359$ and ${\rm d}N/{\rm d}z=0.0339$. The raw observed incidence at $1.5<z<1.9$ is $(3.5\pm0.8)\times10^{-3}$ for $W_r\geq0.4$~\angstromunit, or approximately $4.3\times10^{-3}$ after the threshold-completeness adjustment \citep{ledoux15}. The simulated incidence is about eight times the completeness-corrected observed value. The completeness correction accounts for missed observational detections, whereas mock absorbers are counted directly. The mismatch provides a benchmark for improving models of small-scale, multiphase circumgalactic gas.

\subsection{Implications for stellar enrichment and cosmological simulations}
\label{subsec:enrichment_discussion}

FIRE simulations show that satellite winds and stripped gas supply the CGM, while debris and nonlinear perturbations can promote cooling \citep{FaucherGiguere2016,Hafen2019,Esmerian2021}. Controlled FIRE-2 simulations follow satellites with initial stellar masses of $8\times10^4$--$3.1\times10^8\,M_\odot$, including systems initially at 100--150~kpc \citep{Roy2024}. Stripping and cooling in their mixing layers supply halo gas. These experiments trace cool gas at $T\leq3\times10^4$~K and demonstrate a satellite-driven supply mechanism for the CGM. The quoted stellar masses describe satellite galaxies, while individual enriching-star masses enter the yield comparisons.

An early chemical signature can survive even if the present cold structure formed much later. Interactions could redistribute gas enriched by massive stars before stripping, while star formation in displaced material could add enrichment afterwards, as illustrated by simulations of star formation in stripped tails \citep{tonnesen12}. A chemical pattern produced by a small number of enriching stars is therefore compatible with satellite processing. Models predict that first-star ejecta can leave recognizable abundance patterns in neutral absorbers and low-density gas down to $z\sim3$ \citep{ma17,visbal26,kirihara20}. Confirming the candidate companions and measuring their metallicities and kinematics would help connect the chemical record to the gas's origin and subsequent transport.

The integrated abundance pattern overlaps parts of the metal-poor stellar distributions, while its Si/O exceeds that of much of the absorber comparison sample (Figure~\ref{fig:gas-stars-comparison}). Si/O is particularly informative because explosive oxygen burning in massive stars changes the relative yields of silicon and oxygen \citep{nakamura01,Nomoto2013}. The aluminum abundance further favors core-collapse and hypernova enrichment over a pure pair-instability origin from progenitors of approximately $140$--$260\,M_\odot$ \citep{HegerWoosley2002,Vanni2024}. The Al/Si ratio is similar to that of the Al-enhanced, extremely metal-poor star LAMOST J2217+2104, whose abundance pattern favors massive-star supernova enrichment \citep{aoki18}.

The depletion correction increases Fe/O and improves the stochastic-model overlap while leaving the silicon enhancement intact (Figure~\ref{fig:stellar_model}). The abundance pattern is consistent with massive-star enrichment, including both metal-free and metal-enriched progenitor models. The highlighted Pop~III-plus-wind mixture matches selected ratios but not the observed metallicity when its ejecta are mixed with pristine gas under the adopted neutral-gas assumptions (Figure~\ref{fig:odd-even}). 

At low redshift, such cold, potentially molecular gas could be more widespread than its sparse detections suggest (e.g., \citealt{zou25}). Absorption surveys can test the prevalence of this reservoir while providing constraints on the gas that galaxies accrete and recycle. This connects stellar nucleosynthesis to the cold circumgalactic gas involved in galaxy growth and subsequent star formation.

\section{Conclusions}
\label{sec:conclusions}

We combine high-resolution absorption spectroscopy, ALMA observations and gas and stellar-yield models to investigate J1341+1852 at $z=1.5441$. Our main findings are:

\begin{enumerate}
\item The absorber has $\log N_{\rm HI}=18.24\pm0.06$ and the lowest measured neutral-hydrogen and metal columns among the 66 selected \ci~systems. ALMA detects a potentially associated massive, gas-rich galaxy 156~kpc away in projection. Four additional line candidates suggest a possible group environment.

\item \textsc{CLOUDY} and Meudon models favor dense gas below 100~K and predict molecular hydrogen. The tested single-phase models cannot reproduce neutral carbon and the higher ions simultaneously, supporting additional warmer, more diffuse ionized material.

\item At $[\mathrm{O/H}]=-0.64\pm0.12$, the integrated absorption gives $[\mathrm{Si/O}]=+0.48\pm0.10$ and $[\mathrm{C/O}]=+0.33\pm0.10$. Si/O changes by only 0.09 dex when adopting the central component, and its enhancement persists under both depletion prescriptions. Solar relative abundances fail to reproduce the tested cold-phase Si and Al diagnostics. Stellar yields and stochastic models are consistent with enrichment by a few massive stars, potentially including metal-free core-collapse supernova or hypernova progenitors.

\item None of $10^6$ TNG50-1/SALSA sightlines reproduces the complete absorber. This system provides a benchmark for modelling very cold, multiphase circumgalactic structures and identifies a candidate reservoir of massive-star enrichment signatures well after reionization.
\end{enumerate}

\begin{acknowledgments}

SZ acknowledges support from the National Natural Science Foundation of China (grant no.\ 12673018), Chinese Academy of Sciences (no. E529540101), CASSACA Key Research Project E52H540101 and the NAOC Research Program E5TG540101. This work is sponsored by the Chinese Academy of Sciences (CAS), through grant Y329011V01 to the CAS South America Center for Astronomy (CASSACA). MA acknowledges support from FONDECYT grant no.\ 1252054, ANID Basal Project FB210003, ANID MILENIO NCN2024\_112, and ANID + Vinculaci\'on Internacional + FOVI250261. RJA was supported by FONDECYT grant number 1231718 and by the ANID BASAL project FB210003. KT was supported by the ALMA ANID grant number 31230018. SZ thanks Marc Rafelski for useful comments on an early version of the manuscript.

This paper makes use of the following ALMA data: ADS/JAO.ALMA\#2025.1.01346.S. ALMA is a partnership of ESO (representing its member states), NSF (USA) and NINS (Japan), together with NRC (Canada), NSTC and ASIAA (Taiwan), and KASI (Republic of Korea), in cooperation with the Republic of Chile. The Joint ALMA Observatory is operated by ESO, AUI/NRAO and NAOJ. This paper includes data gathered with the 6.5-m Magellan Telescopes at Las Campanas Observatory, Chile. We thank the observatory staff for their support. 
\end{acknowledgments}

\begin{contribution}
SZ designed the project and led the preparation of the telescope proposals, the reduction and analysis of the data, and the writing of the manuscript. PN, PPJ, MA, ZYZ, FC, RA, CL, SL, PC, RHC and KT contributed to the ALMA or NOEMA proposals. YW and XF contributed to the MIKE proposals and observations. ZC, LJ and TM contributed to the Subaru proposals. LW, VD and NY contributed to the modelling of stellar yields. DN and FAG contributed to the cosmological simulations. All authors discussed the results and commented on the manuscript.
\end{contribution}

\restartappendixnumbering
\onecolumngrid
\appendix

\section{Supporting Figures and Tables}
\label{app:additional}
\label{app:diagnostics}
\label{app:components}
\label{app:models}
\label{app:yields}
\label{app:simulation}
\label{app:alma}

The following figures and tables provide supporting measurements and model comparisons discussed in the main text.

\begin{figure}[!htbp]
\centering
\includegraphics[width=0.6\linewidth]{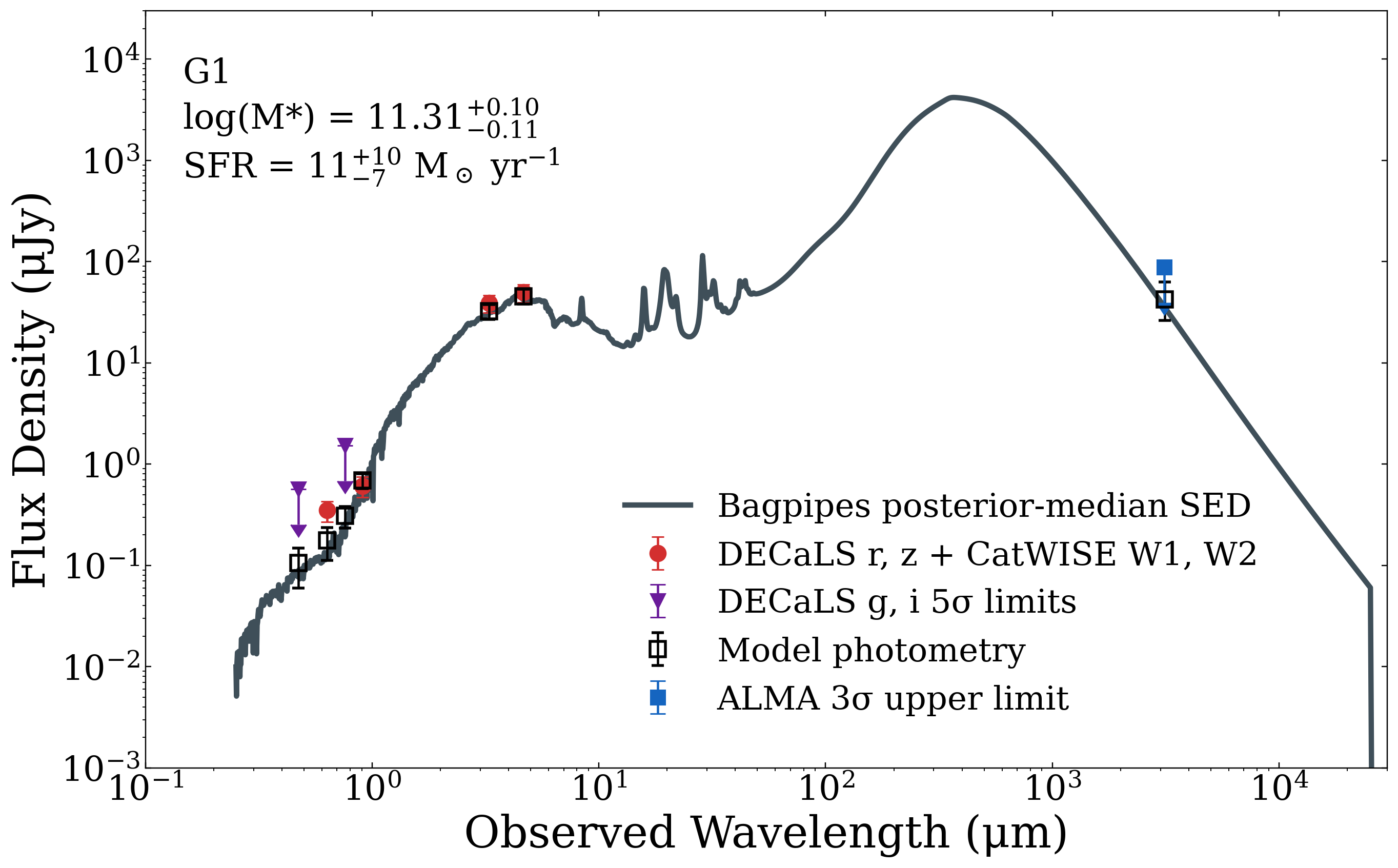}
\caption{\textbf{SED fit of G1.} \textsc{Bagpipes} gives $\log(M_\star/M_\odot)=11.31^{+0.10}_{-0.11}$ at $z=1.5441$ \citep{Carnall2018}. Adopting $f_{\rm gas}=M_{\rm mol}/(M_{\rm mol}+M_\star)=0.4$--0.8 gives a CO-based stellar-mass range of $4.8\times10^{10}$--$2.9\times10^{11}\,M_\odot$, consistent with the SED estimate.}  \label{fig:g1_sed}
\end{figure}

\startlongtable
\begin{deluxetable*}{@{}lccccc@{}}
\tabletypesize{\scriptsize}
\tablewidth{0pt}
\tablecaption{\textbf{Absorption-line widths and column densities.} Central components are bold. Column densities are in cm$^{-2}$.\label{table:j1341_components_adopted_ci_cii_test}}
\tablehead{Ion & Component & $v$ (km s$^{-1}$) & $b$ (km s$^{-1}$) & $\log N$ & Total $\log N$ \\}
\startdata
\ci & low-b & $-40.0$ & $9.64 \pm 7.08$ & $12.00$\textsuperscript{f} & $13.47 \pm 0.03$ \\
 & \textbf{0} & {\boldmath $+0.0$} & {\boldmath $8.32 \pm 0.28$} & {\boldmath $13.44 \pm 0.01$} & \\
 & low-r & $+35.0$ & $7.79 \pm 10.93$ & $11.86 \pm 0.51$ & \\
\hline
\ci$^\ast$ & low-b & $-40.0$ & $9.64 \pm 7.08$ & $12.15 \pm 0.40$ & $13.21 \pm 0.12$ \\
 & \textbf{0} & {\boldmath $+0.0$} & {\boldmath $8.32 \pm 0.28$} & {\boldmath $13.12 \pm 0.03$} & \\
 & low-r & $+35.0$ & $7.79 \pm 10.93$ & $11.76 \pm 0.77$ & \\
\hline
\ci$^{\ast\ast}$ & low-b & $-40.0$ & $9.64 \pm 7.08$ & $11.30$\textsuperscript{f} & $12.60 \pm 0.23$ \\
 & \textbf{0} & {\boldmath $+0.0$} & {\boldmath $8.32 \pm 0.28$} & {\boldmath $12.47 \pm 0.13$} & \\
 & low-r & $+35.0$ & $7.79 \pm 10.93$ & $11.66 \pm 0.77$ & \\
\hline
\oi & \textbf{0} & {\boldmath $+0.0$} & {\boldmath $8.30$}\textsuperscript{f} & {\boldmath $14.29 \pm 0.10$}\textsuperscript{s} & $14.29 \pm 0.10$ \\
\hline
\hi & \textbf{0} & {\boldmath $+0.0$} & {\boldmath $8.30$}\textsuperscript{f} & {\boldmath $18.24 \pm 0.06$} & $18.24 \pm 0.06$ \\
\hline
\cii & high-b & $-20.0$ & $7.21 \pm 1.47$ & $13.58 \pm 0.07$\textsuperscript{q} & $14.20 \pm 0.04$\textsuperscript{q} \\
 & \textbf{0} & {\boldmath $+0.0$} & {\boldmath $8.32$}\textsuperscript{f} & {\boldmath $13.92 \pm 0.08$}\textsuperscript{q} & \\
 & high-r & $+20.0$ & $11.29 \pm 2.21$ & $13.59 \pm 0.07$\textsuperscript{q} & \\
\hline
\cii$^\ast$ & \textbf{0} & {\boldmath $+0.0$} & {\boldmath $8.30$}\textsuperscript{f} & {\boldmath $13.08 \pm 0.11$}\textsuperscript{p} & $13.32 \pm 0.10$\textsuperscript{p} \\
 & blue & $-8.2 \pm 3.80$ & $8.30$\textsuperscript{f} & $12.95 \pm 0.18$ & \\
\hline
\mgii & high-b & $-20.0$ & $0.27 \pm 0.49$ & $11.67 \pm 2.93$\textsuperscript{d} & $13.35 \pm 0.34$\textsuperscript{d} \\
 & \textbf{0} & {\boldmath $+0.0$} & {\boldmath $10.05 \pm 0.08$} & {\boldmath $13.31 \pm 0.00$}\textsuperscript{d} & \\
 & high-r & $+20.0$ & $10.26 \pm 0.46$ & $12.20 \pm 0.02$\textsuperscript{d} & \\
\hline
\feii & \textbf{0} & {\boldmath $+0.0$} & {\boldmath $8.81 \pm 0.15$} & {\boldmath $12.81 \pm 0.01$}\textsuperscript{d} & $12.87 \pm 0.07$\textsuperscript{d} \\
 & high-r & $+20.0$ & $15.79 \pm 4.51$ & $11.97 \pm 0.11$\textsuperscript{d} & \\
\hline
\sii & high-b & $-20.0$ & $9.52$\textsuperscript{f} & $12.74 \pm 0.05$ & $13.59 \pm 0.01$ \\
 & \textbf{0} & {\boldmath $+0.0$} & {\boldmath $9.52$}\textsuperscript{f} & {\boldmath $13.50 \pm 0.01$} & \\
 & high-r & $+20.0$ & $9.52$\textsuperscript{f} & $12.19 \pm 0.16$ & \\
\hline
\alii & high-b & $-20.0$ & $9.18$\textsuperscript{f} & $11.21 \pm 0.06$ & $12.34 \pm 0.01$ \\
 & \textbf{0} & {\boldmath $+0.0$} & {\boldmath $9.18$}\textsuperscript{f} & {\boldmath $12.24 \pm 0.01$} & \\
 & high-r & $+20.0$ & $9.18$\textsuperscript{f} & $11.47 \pm 0.03$ & \\
\hline
Zn\,{\sc ii} & \textbf{0} & {\boldmath $+0.0$} & $8.30$\textsuperscript{f} & {\boldmath $<11.68$}\textsuperscript{u} & $\cdots$ \\
\hline
\siii & \textbf{0} & {\boldmath $+0.0$} & {\boldmath $8.30$}\textsuperscript{f} & {\boldmath $13.96 \pm 0.60$} & $13.98 \pm 0.56$ \\
 & high-r & $+20.0$ & $6.70$\textsuperscript{f} & $12.41 \pm 0.56$ & \\
\hline
\aliii & high-b & $-20.0$ & $15.89 \pm 4.50$ & $11.60 \pm 0.10$ & $12.26 \pm 0.02$ \\
 & \textbf{0} & {\boldmath $+0.0$} & {\boldmath $9.37 \pm 0.82$} & {\boldmath $12.05 \pm 0.03$} & \\
 & high-r & $+20.0$ & $10.87 \pm 3.56$ & $11.45 \pm 0.12$ & \\
\hline
\siiv & \textbf{0} & {\boldmath $+0.0$} & {\boldmath $13.11$}\textsuperscript{f} & {\boldmath $12.82^{+0.05}_{-0.06}$}\textsuperscript{m} & $\cdots$ \\
\hline
\civ & high-b & $-20.0$ & $12.82 \pm 0.45$ & $13.39 \pm 0.02$ & $13.90 \pm 0.01$ \\
 & \textbf{0} & {\boldmath $+0.0$} & {\boldmath $13.11 \pm 0.99$} & {\boldmath $13.38 \pm 0.02$} & \\
 & high-r & $+20.0$ & $16.91 \pm 0.53$ & $13.50 \pm 0.01$ & \\
\enddata

\tablecomments{Adopted \ci~uncertainties are retained; \oi, \hi~and \siii~are from X-shooter.
\textsuperscript{f}Fixed.
\textsuperscript{q}Fixed-width \cii~fit ($\Delta\chi^2=8.50$ versus free width), used for abundance and model comparisons; imposed-width uncertainty excluded.
\textsuperscript{s}Includes the instrumental-width systematic.
\textsuperscript{p}Fixed central \cii$^\ast$~with 0.11-dex error approximately propagated into the total.
\textsuperscript{d}Adopted \mgii/\feii~columns with updated errors and refitted widths; blue \mgii~and total \feii~depend strongly on the component model.
\textsuperscript{u}Central-component Zn upper limit.
\textsuperscript{m}Central MIKE \siiv~$\lambda1393$ from the $v=0$ flux bin at fixed \civ~width. Errors include only bin noise at fixed continuum, width and instrumental response. Only the central component is reported; $\lambda1402$ is a model prediction.
MIKE totals include covariance except \ci. Additional saturation, continuum and calibration systematics are excluded; 0.00 denotes rounding.}
\end{deluxetable*}

\subsection{Single-phase and Constant-pressure Tests}
\label{subsec:single_phase}

\begin{figure*}[!htbp]
\centering
\includegraphics[width=0.7\linewidth]{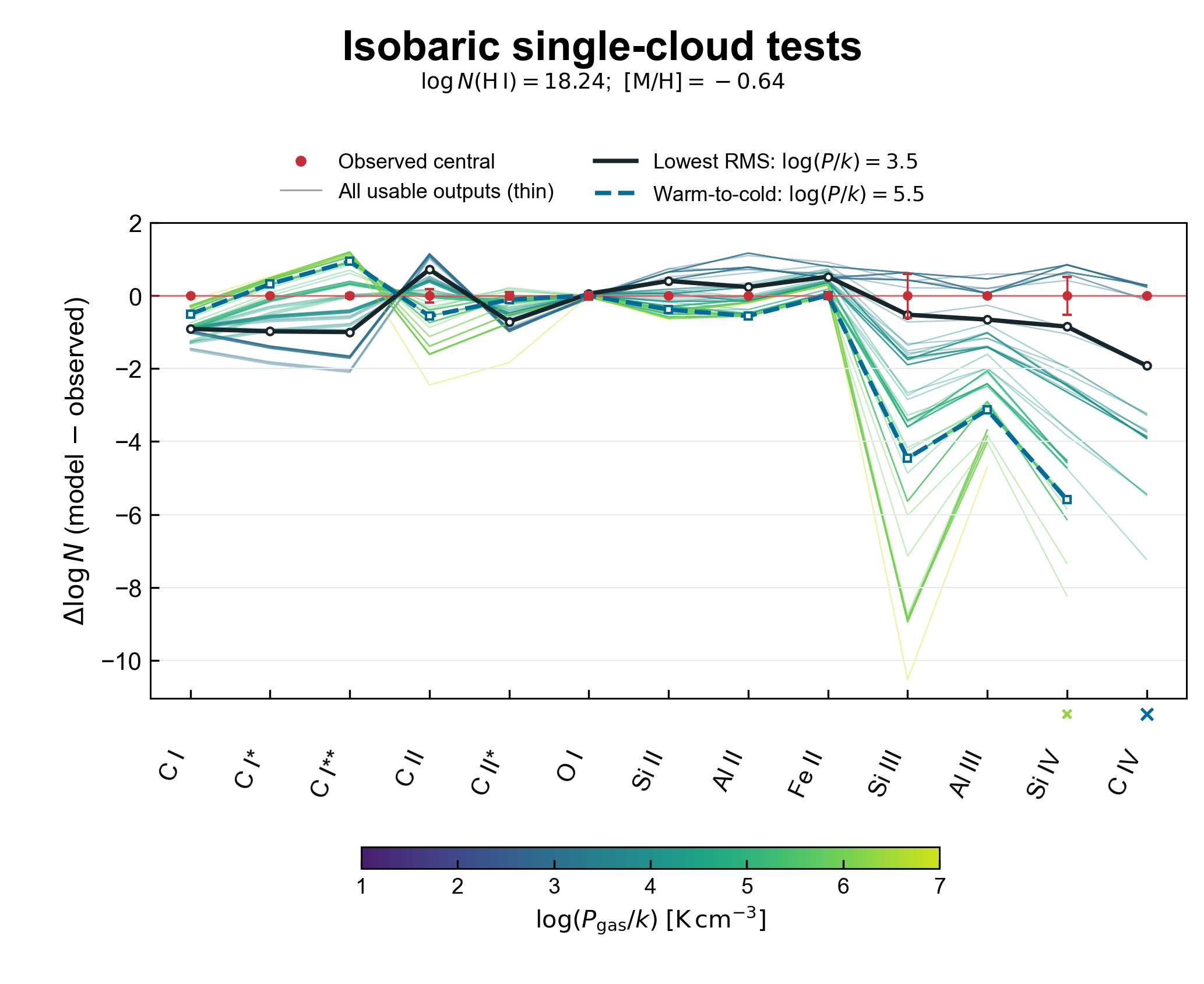}
\caption{\textbf{Constant-pressure single-cloud tests.} Models vary pressure, radiation and depletion at $[\mathrm{M/H}]=-0.64$ and $\log N_{\rm HI}=18.24$. No tested model reproduces the complete ionic pattern (Appendix~\ref{subsec:single_phase}).}
  \label{fig:isobaric}
\end{figure*}

We first tested single-phase models against the central-component and total columns separately. Weakly ionized models that produce \ci~underpredict \siii, \siiv, \aliii~and \civ, whereas more highly ionized models underproduce \ci~and overproduce \cii. As a complementary test, we allowed temperature and density to vary with depth in a constant-pressure cloud (Figure~\ref{fig:isobaric}). These models explored $1\leq\log[(P_{\rm gas}/k)/(\mathrm{K\,cm^{-3}})]\leq7$, with $[\mathrm{M/H}]=-0.64$ and a stopping column of $\log N_{\rm HI}=18.24$. The incident field comprised an unattenuated KS19 background supplemented by $10^{-5}$, $10^{-4}$ or $10^{-3}$ of the standard Draine field \citep{khaire19,draine78,draine96}. We adopted an \hi~cosmic-ray ionization rate of $2\times10^{-15}\,\mathrm{s^{-1}}$ and tested grain-free, undepleted gas and linked depletion patterns with $\delta_{\rm Fe}=-0.31$ dex, defined in Section~\ref{subsec:dust_tests}. No tested single-cloud model reproduced the full ionic pattern.

\subsection{Additional Stellar-yield Fits}
\label{subsec:additional_yields}

\begin{figure*}[!htbp]
\centering
\includegraphics[width=0.7\linewidth]{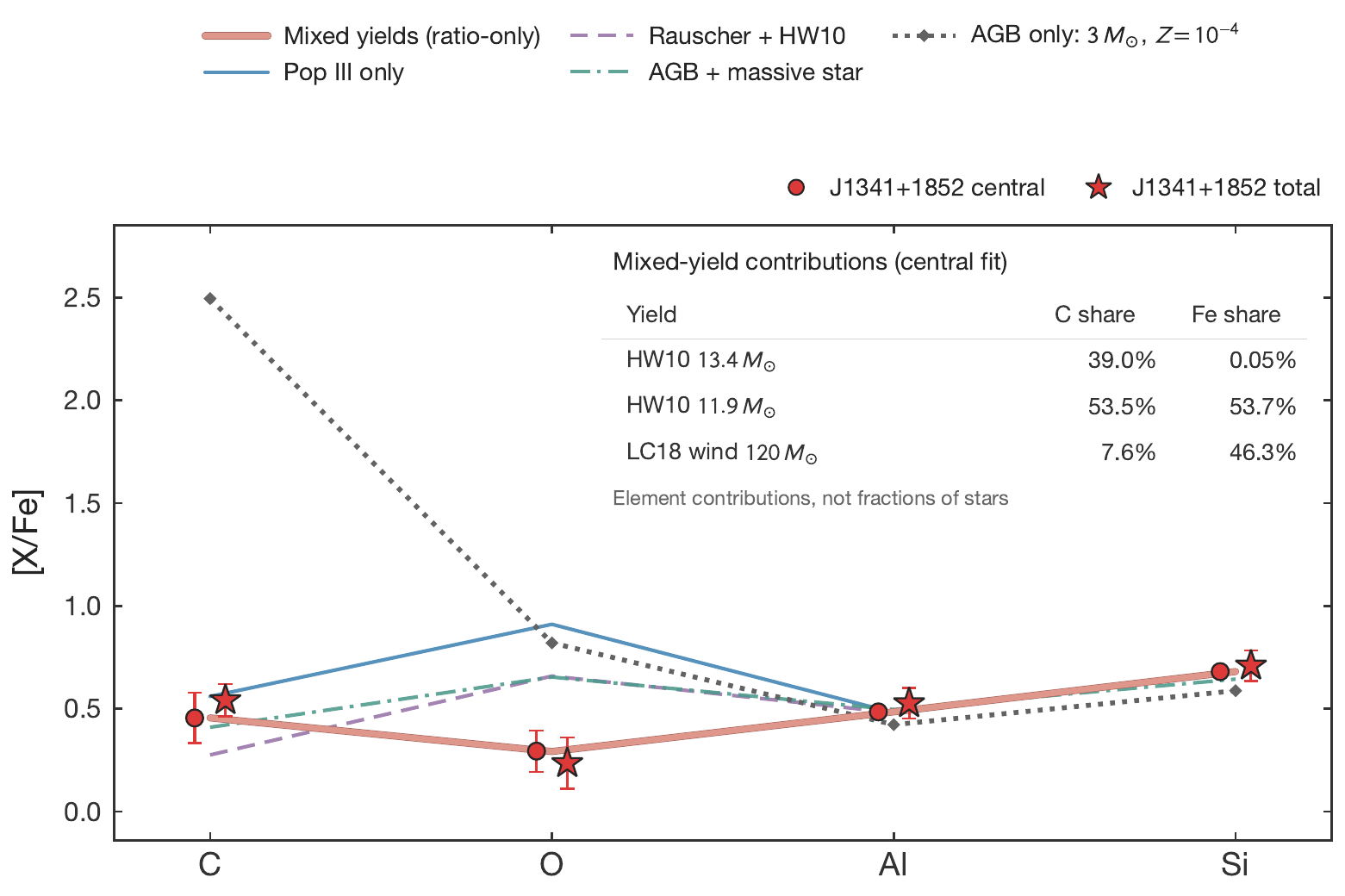}
\caption{\textbf{Illustrative enrichment mixtures.} Central (circles) and integrated (stars) ratios have $1\sigma$ errors. Models and their metallicity test are described in Appendix~\ref{subsec:additional_yields}. The inset gives carbon and iron yield contributions.}
  \label{fig:odd-even}
\end{figure*}

Additional illustrative mixtures use the \textsc{StarFit} database \citep{StarFit} (Figure~\ref{fig:odd-even}). Elemental number yields for C, O, Mg, Al, Si and Fe are combined linearly and converted to abundance ratios on the database's solar scale, without IMF averaging. We test Pop~III-only mixtures, solar-metallicity Rauscher yields combined with HW10 Pop~III ejecta, and AGB plus massive-star ejecta \citep{HegerWoosley2010,Rauscher2002,Cristallo2015}. A $3\,M_\odot$, $Z=10^{-4}$ AGB model provides a reference. Another mixture combines two HW10 Pop~III supernovae with a rotating, metal-enriched LC18 wind \citep{LimongiChieffi2018}. Curves were selected using the central-component ratios and compared with integrated ratios without refitting. Saturated \mgii~was excluded. The inset quantifies carbon and iron yield contributions. The tested AGB patterns leave discrepancies in C, O and Al. The highlighted Pop~III-plus-wind mixture matches selected metal-to-metal ratios but not the observed metallicity under the adopted neutral-gas and pristine-dilution assumptions. Yield comparisons must therefore account for the absolute metallicity, dilution and subsequent mixing as well as the relative abundances \citep{klessen23}.

\begin{table*}[!t]
\centering
\caption{\textbf{Rest-frame equivalent widths in TNG50-1/SALSA.} The two analogues match both \ci~multiplets and \cii~$\lambda1334$, \oi~$\lambda1302$ and \sii~$\lambda1526$ within a factor of two. The last column gives equivalent widths from the stack of 822 spectra matching both \ci~equivalent widths within $3\sigma$ (Section~\ref{subsec:simulation}).\label{table:j1341_salsa_ci_stack}}
\scriptsize
\setlength{\tabcolsep}{4pt}
\begin{tabular}{@{}lcccc@{}}
\hline
\colhead{Ion} & \colhead{Observed $W_r$} & \colhead{189432 $W_r$} & \colhead{57444 $W_r$} & \colhead{822-sightline stack $W_r$} \\
\colhead{} & \colhead{(\angstromunit)} & \colhead{(\angstromunit)} & \colhead{(\angstromunit)} & \colhead{(\angstromunit)} \\
\hline
\hi~$\lambda1215$    & $ 0.76 \pm 0.08$ & 6.71 & 5.11 & 17.19 \\
\ci~$\lambda1560$    & $0.08 \pm 0.01$  & 0.07 & 0.06 & 0.08 \\
\ci~$\lambda1656$    & $0.08 \pm 0.01$  & 0.07 & 0.05 & 0.07 \\
\cii~$\lambda1334$   & $0.19 \pm 0.002$ & 0.33 & 0.33 & 1.13 \\
\oi~$\lambda1302$    & $0.08 \pm 0.01$  & 0.10 & 0.05 & 0.65 \\
\sii~$\lambda1526$   & $0.08 \pm 0.004$ & 0.16 & 0.14 & 0.76 \\
\mgii~$\lambda2796$  & $0.31 \pm 0.01$  & 0.34 & 0.30 & 1.64 \\
\mgii~$\lambda2803$  & $0.27 \pm 0.01$  & 0.29 & 0.23 & 1.49 \\
\siii~$\lambda1206$  & $0.16 \pm 0.02$  & 0.30 & 0.30 & 1.19 \\
\siiv~$\lambda1402$  & $0.20 \pm 0.004$ & 0.18 & 0.23 & 0.62 \\
\civ~$\lambda1548$   & $0.21 \pm 0.005$ & 0.82 & 0.91 & 1.45 \\
\hline
\end{tabular}
\end{table*}

\begin{figure*}[!htbp]
\centering
\makebox[0pt][r]{\raisebox{-\height}{\textbf{A}}\hspace{4pt}}%
\raisebox{-\height}{\includegraphics[width=0.65\linewidth]{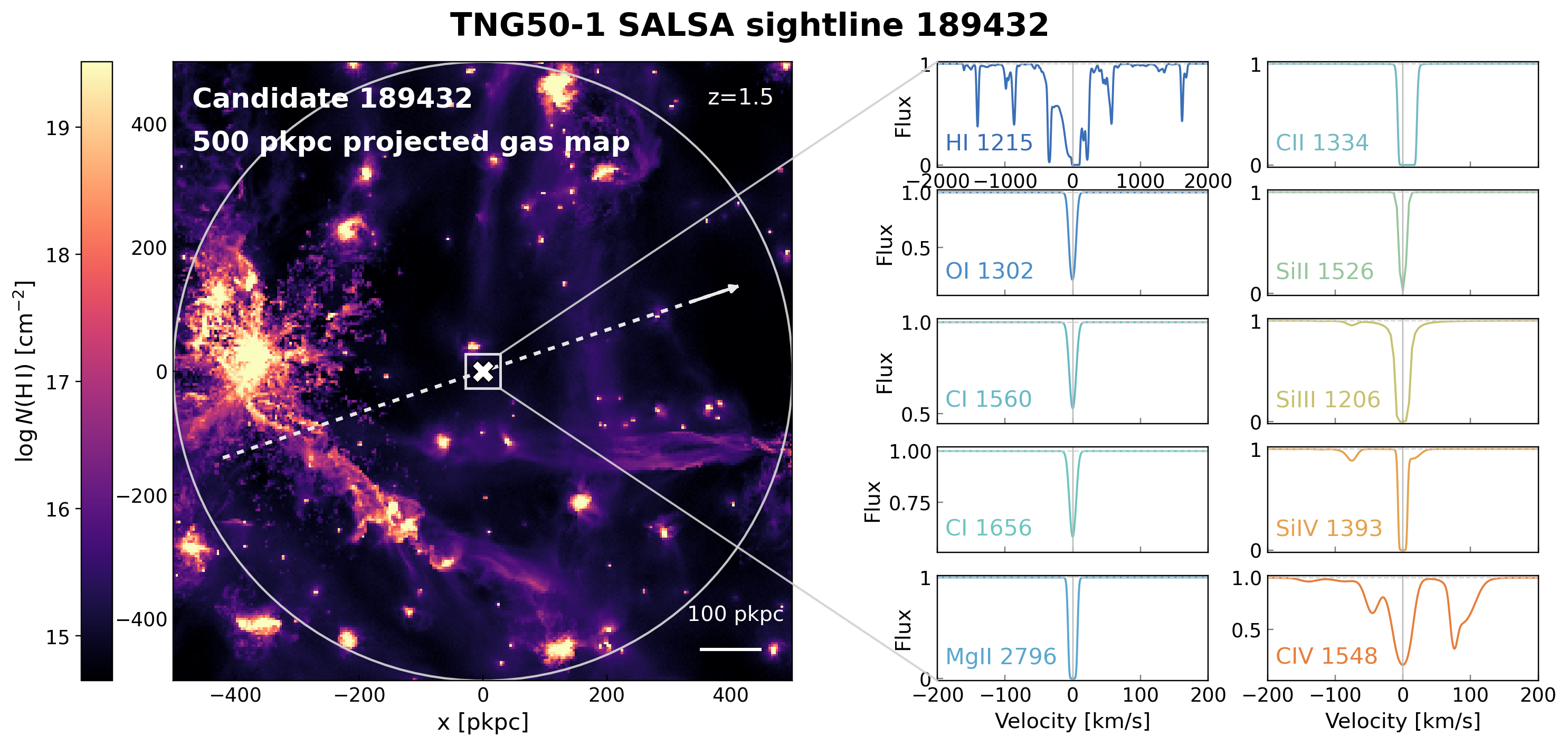}}\par\medskip
\makebox[0pt][r]{\raisebox{-\height}{\textbf{B}}\hspace{4pt}}%
\raisebox{-\height}{\includegraphics[width=0.65\linewidth]{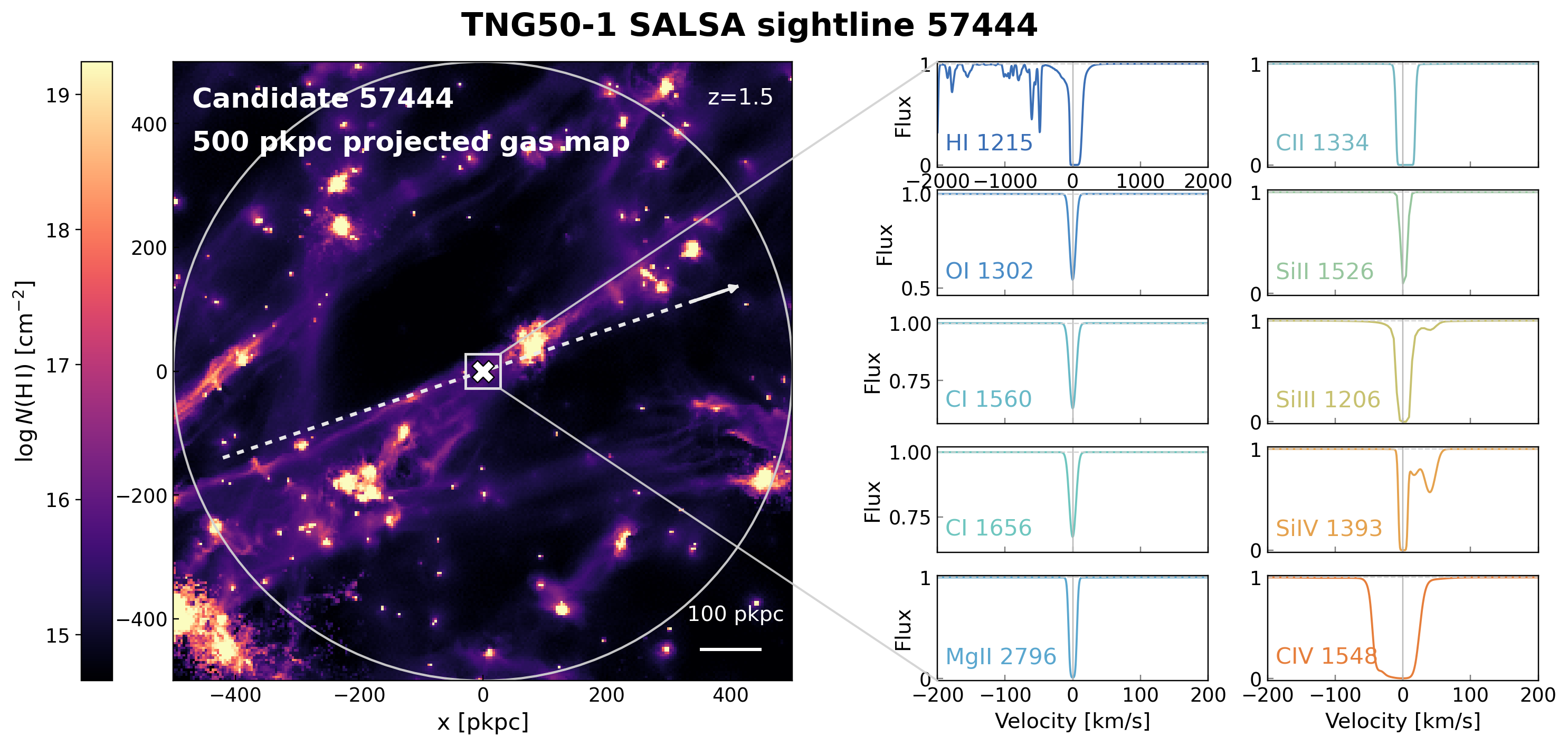}}
\caption{\textbf{Two TNG50-1/SALSA metal-line analogues.} Sightlines 189432 (\textbf{A}) and 57444 (\textbf{B}) match the factor-of-two selection but retain much stronger Ly$\alpha$ absorption (Section~\ref{subsec:simulation}).}
  \label{fig:tng}
\end{figure*}

\clearpage
\bibliographystyle{aasjournalv7.1}
\bibliography{ms}

\suppressAffiliationsfalse
\allauthors

\end{document}